\documentclass{aa}

\usepackage{multirow}
\usepackage{array}

\usepackage{amsmath}
\usepackage{pifont}
\usepackage{graphicx}   % Including figure files
\usepackage{graphics}
\usepackage{amssymb}    % Extra maths symbols
\usepackage{bm}         % Bold math symbols
\usepackage{csvsimple}
\usepackage{multirow}
\usepackage{siunitx} % for \num{} notation
\usepackage[utf8]{inputenc}
\usepackage{dirtytalk}
\usepackage{xparse}
\usepackage{txfonts}
\usepackage{lastpage}
\usepackage{svg}

\usepackage[pdfpagelabels=false]{hyperref}      % Hyperlinks
\hypersetup{colorlinks=true,linkcolor=blue,citecolor=blue,filecolor=blue,urlcolor=blue,}

\newcommand{\orcid}[1]{\href{https://orcid.org/#1}{\includegraphics[width=10pt]{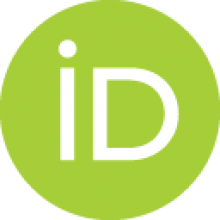}}}
\begin{document}

\renewcommand{\figureautorefname}{Fig.} % Fig. 1 but Figs 1 and 2
\renewcommand{\equationautorefname}{Eq.} % or equation (1) ?
\renewcommand{\sectionautorefname}{Section} % or Sec. or Sect. ?
\renewcommand{\subsectionautorefname}{Section}
\renewcommand{\subsubsectionautorefname}{Section}
\renewcommand{\appendixautorefname}{Appendix} % does not work yet

\title{The 70\,pc scale SMA 199$-$314\, GHz line survey of M82's center}
\titlerunning{SMA M82 Wide-band Survey}

\author{Jakob den Brok \inst{1, 2}\fnmsep\thanks{\email{jakob.denbrok@gmail.com}} \orcid{0000-0002-8760-6157}
    \and
    Cosima Eibensteiner \inst{3,}\thanks{Jansky Fellow of the National Radio Astronomy Observatory}
    \orcid{0000-0002-1185-2810}
    \and
    Ivana Bešlić \inst{4}
    \orcid{0000-0003-0583-7363}
    \and
    Eric W. Koch \inst{2,5}
    \orcid{0000-0001-9605-780X}
    \and
    Qizhou Zhang \inst{2}
    \orcid{0000-0003-2384-6589}
    \and 
    Jeffrey G. Mangum \inst{3}
    \orcid{0000-0003-1183-9293}
    \and
    Eva Schinnerer \inst{1}
    \orcid{0000-0002-3933-7677}
    \and 
    Pedro K. Humire \inst{6}
    \orcid{0000-0003-3537-4849}
    \and 
    Craig Yanitski 
    \orcid{0009-0009-3294-6320}  
    \and
    María J. Jiménez-Donaire \inst{7,8}
    \orcid{0000-0002-9165-8080}
    \and 
    Sergio Martín \inst{9,10}
    \orcid{0000-0001-9281-2919}
    \and
    Adam K. Leroy \inst{11,12}
    \orcid{0000-0002-2545-1700}
    \and 
    Erica Behrens \inst{13}
    \orcid{0000-0002-9931-1313}
    \and 
    Rebecca C. Levy \inst{14}
    \orcid{0000-0003-2508-2586}
    \and 
    Ashley T. Barnes \inst{15}
    \orcid{0000-0003-0410-4504}
    \and 
    Frank Bigiel \inst{16}
    \orcid{0000-0003-0166-9745}
    %
    %\and
    %Antonio Usero \inst{11}
    %\orcid{0000-0003-1242-505X}
    %
     %
    \and 
    Erik Rosolowsky \inst{17}
    \orcid{0000-0002-5204-2259}
    \and 
    Daniel A. Dale \inst{18}
    \orcid{0000-0002-5782-9093}
    \and
    Hsi-An Pan \inst{19}
    \orcid{0000-0002-1370-6964}
    \and 
    Jérôme Pety \inst{4,20}
    \orcid{0000-0003-3061-6546}
    \and 
    Miguel Querejeta \inst{8}
    \orcid{0000-0002-0472-1011}
        \and 
    Aditi Sinha \inst{21}
    \orcid{0009-0007-8320-2829}
    \and 
    Sophia K. Stuber \inst{22, 23}
    \orcid{0000-0002-9333-387X}
    \and 
    Juan Luis Verbena \inst{21} 
    \orcid{0000-0001-8835-218X}
    \and 
    Thomas G. Williams \inst{24}
    \orcid{0000-0002-0012-2142}
    \and 
    David Wilner \inst{2}
    \orcid{0000-0003-1526-7587}
    \and 
    Valencia Zhang \inst{25}
    \orcid{0009-0007-2660-7635}
}

   \institute{
     %1
     Max-Planck-Institut für Astronomie, Königstuhl 17, D-69117, Heidelberg, Germany
     \and %2 
     Center for Astrophysics $\mid$ Harvard \& Smithsonian, 60 Garden St., 02138 Cambridge, MA, USA
    \and %3
     National Radio Astronomy Observatory, 520 Edgemont Road, Charlottesville, VA 22903, USA
     \and %4
     LUX, Observatoire de Paris, PSL Research University, CNRS, Sorbonne Universités, 75014 Paris, France
     \and %5
     Dominion Radio Astrophysical Observatory, Herzberg Astronomy \& Astrophysics, National Research Council Canada, 717 White Lake Rd., Kaleden, BC, V0H 1K0, Canada
     \and %6
     Departamento de Astronomia, Instituto de Astronomia, Geofísica e Ciências Atmosféricas da USP, Cidade Universitária, 05508-090 São Paulo, SP, Brazil
     \and %7
     AURA, ESA Office, Space Telescope Science Institute, 3700 San Martin Drive, Baltimore, MD 21218, USA
     \and % 8
     Observatorio Astronómico Nacional (IGN), C/Alfonso XII 3, Madrid E-28014, Spain
     \and %9
     Joint ALMA Observatory, Alonso de Córdova 3107, Vitacura 763-0355, Santiago de Chile, Chile
     \and %10
     European Southern Observatory, Alonso de Córdova 3107, Vitacura 763-0355, Santiago de Chile, Chile
     \and %11
     Department of Astronomy, The Ohio State University, 140 West 18th Avenue, Columbus, OH 43210, USA
     \and %12
     Center for Cosmology and Astroparticle Physics (CCAPP), 191 West Woodruff Avenue, Columbus, OH 43210, USA
     \and %13
    Department of Astronomy, University of Virginia, P. O. Box 400325, 530 McCormick Road, Charlottesville, VA 22904, USA
    \and % 14
     Space Telescope Science Institute, 3700 San Martin Drive, Baltimore, MD 21218, USA
     \and % 15
     European Southern Observatory (ESO), Karl-Schwarzschild-Straße 2, 85748 Garching, Germany
     \and %16
     Argelander-Institut für Astronomie, University of Bonn, Auf dem Hügel 71, 53121 Bonn, Germany
     \and %17
     Department of Physics, University of Alberta, Edmonton, Alberta, T6G 2E1, Canada
     \and %18
     Department of Physics and Astronomy, University of Wyoming, Laramie, WY 82071, USA
     \and %19
     Department of Physics, Tamkang University, No.151, Yingzhuan Road, Tamsui District, New Taipei City 251301, Taiwan
     \and %20
     IRAM, 300 rue de la Piscine, 38400 Saint Martin d'Héres, France
     \and %21
     I. Physikalisches Institut der Universität zu Köln, Zülpicher Straße 77, 50937, Köln, Germany
     \and %22
     National Astronomical Observatory of Japan, 2-21-1 Osawa, Mitaka, Tokyo 181-8588, Japan
     \and %23
     Max Planck Institute for Radio Astronomy, Auf dem Hügel 69, 53121 Bonn, Germany
     \and %24
     UK ALMA Regional Centre Node, Jodrell Bank Centre for Astrophysics, Department of Physics and Astronomy, The University of Manchester, Oxford Road, Manchester M13 9PL, UK
     \and %25
     Department of Physics, Harvard University, Harvard University, Cambridge, MA 02138, USA 
    }

%\date{Received XX; accepted YY}
\date{}
\authorrunning{den Brok et al.}

\vspace{-2cm}
\abstract{
We present Submillimeter Array (SMA) observations of the central molecular zone of M82, spanning from 199 to 314\,GHz at a physical scale of 70\,pc. We describe the calibration, imaging, and analysis strategy, and report the detection of 41 spectral lines from 19 molecular and atomic species, including isotopologs. Combined with  NOEMA 3\,mm observations, {the $^{13}$CO and C$^{18}$O} line ratios between the 2--1 and 1--0 transitions {exceed} unity. The measured isotopolog ratios, including $^{13}$CO/$^{12}$CO and $^{13}$CO/C$^{18}$O, are comparable to those observed in local ultraluminous infrared galaxies and are consistent with a chemically enriched interstellar medium shaped by past massive star formation. The molecular emission of other species reveals significant chemical differentiation across the three main molecular knots in the center of M82. The nuclear knot shows enhanced emission from the recombination line, CN, and HNC. This is consistent with a stronger local radiation field, while the northern knot exhibits enhanced abundances of several chemically complex species, including CH$_3$C$_2$H and H$_2$CO. This is indicative of localized variations in excitation and chemical processing. 
{The molecular inventory overall is consistent with widespread photon-dominated region chemistry in M82. Compared to NGC253,  we find higher fractional abundances in terms of the beam-averaged column density ratio with respect to C$^{18}$O of CH$_3$C$_2$H and H$_2$CO and an underabundance of CH$_3$OH, HCN, N$_2$H$^{+}$, and C$^{34}$S. However, the differences in observational sensitivity limit a direct comparison of the completeness of the molecular inventories at fainter line levels in M82 with other starbursts, such as NGC253}.
Together, {the data products we release with this publication} establish a resolved line {atlas} for an evolved starburst and demonstrate the diagnostic power of wide-band high-sensitivity spectral surveys, which will soon become routine with broadband upgrades to wSMA, NOEMA, and ALMA WSU.
}

\maketitle
%%%%%%%%%%%%%%%%%%%%%%%%%%%%%%%%%%%%%%%%%%%%%%%%%%%%%%%%%%%%%%%%%%%%%
%
%.     Introduction
%
%%%%%%%%%%%%%%%%%%%%%%%%%%%%%%%%%%%%%%%%%%%%%%%%%%%%%%%%%%%%%%%%%%%%%

\section{Introduction} \label{sec:intro}

Molecular gas in the interstellar medium (ISM) plays a crucial role in the star formation processes. Cold dense clouds of molecular gas serve as the primary reservoir, and their physical and chemical conditions control the onset of star formation \citep[e.g., see reviews by][]{Omont2007,Kennicutt2012, Schinnerer2024}. Additionally, various processes within the ISM, such as radiative transfer, heating and cooling, and stellar feedback, all affect the chemical and physical composition of the gas to various degrees. Therefore, measurements of the emission from numerous molecular species provide the most direct path to a full understanding of the processes by which stars form from (dense) molecular clouds. Furthermore, a multi-transition molecular analysis enables an understanding of key aspects of the interplay between molecular gas and star formation. This includes observationally determining and quantifying the relative balance of turbulence, magnetic field, and gravitational energy \citep[e.g.,][]{Krumholz2005, Padoan2011} and describing how these properties vary and depend on the galactic environment \citep[e.g., ][]{Sun2020,Sun2022}.

Studying the bulk distribution and dynamics of the molecular ISM still relies predominantly on observations of low-$J$ rotational transitions of the CO molecule, in particular for extragalactic surveys \citep[][]{Schinnerer2024}.  Mapping the molecular gas using CO emission across entire nearby galaxy disks at $<$100\,pc spatial scales, the scale of giant molecular clouds (GMCs), has recently become common with advances in submillimeter interferometers \citep[e.g.,][]{Schinnerer2013,Leroy2021,Maeda2022,Koda2023,Querejeta2023, denBrok2025_M51, Liu2025}. These observations have been critical in constraining molecular cloud timescales \citep[e.g.,][]{Chevance2020} and in identifying to which degree the galactic environment affects the bulk distribution and dynamical properties of the molecular gas \citep[][]{Sun2022}. A main limitation, however, is the fact that CO emission remains optically thick, resulting in low effective critical densities of about $100{-}1000\,\rm cm^{-3}$ for the low-$J$ transitions \citep{Shirley2015}. Therefore, the low-$J$ CO transitions trace the bulk molecular gas in the ISM \citep{Bolatto2013,Heyer2015} and not necessarily the dense gas directly involved in star formation.

\begin{figure*}
    \centering
    \includegraphics[width=0.8\textwidth]{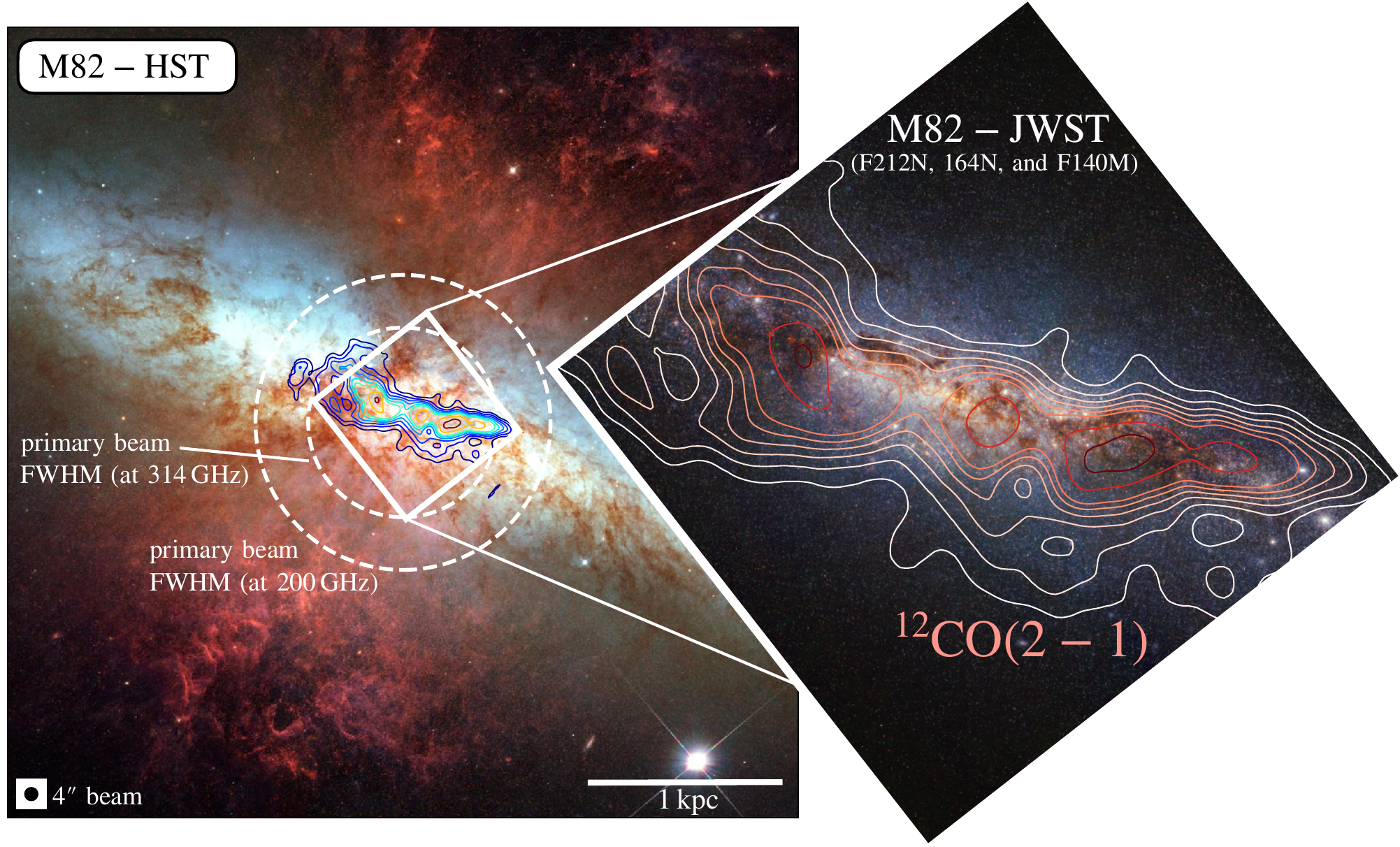}
    \caption{\textbf{Observation footprint.} \textit{Left}: HST composite image of M82. The two dashed circles illustrate the FWHM of the SMA primary beam (corresponding to the imaged field of view) at 200 GHz and 314\,GHz. \textit{Right}: CO(2-1) integrated intensity within the center of M82 overlaid on a NIRCam JWST background image. The CO(2-1) contours are drawn in arbitrary intervals from 300 to 2000 K\,km\,s$^{-1}$ and are shown for reference. HST image credit: \textit{NASA, ESA and the Hubble Heritage Team (STScI/AURA). Acknowledgment: J. Gallagher (University of Wisconsin), M. Mountain (STScI) and P. Puxley (NSF). } JWST image credit: \textit{Proposal: 1701 (M. Marin). Image processing: Alyssa Pagan (STScI).}  }
    \label{fig:M82_overview}
\end{figure*}

Molecular transitions at higher critical (or effective) densities enable measurements of the denser gas phases in galaxies. Galactic and extragalactic studies have focused on low-$J$ transitions of HCN, HNC, HCO$^+$, CS, and N$_2$H$^+$, which have typical critical densities of ${>}10^{4}\,\rm cm^{-3}$, to probe the denser molecular gas \citep[e.g., ][]{Kauffmann2017, JDonaire2019, Humire2020, Martin2021,Levy2021, JimenezDonaire2023, Neumann2023, Stuber2025b, Li2025} {associated with star formation \citep{Gao2004,Gao2004_SF}}. Compared to CO, these transitions are fainter by 1--2 orders of magnitude, however, and they therefore require longer integration periods or more sensitive instruments to ensure a detection. Even less abundant molecular transitions in the millimeter regime are detectable in many external galaxies, which enables us to probe different physical processes within the molecular ISM in galaxies \citep[][]{Meier2004,Aladro2011, Meier2012, Martin2015, Martin2021,Eibensteiner2022}.

The detection of multiple molecular transition species has been aided by the advent and improvement of instruments operating at millimeter wavelengths over the course of the twenty-first century. This includes telescopes with a larger collecting area, low noise receivers, and spectrometers that can cover a wide frequency coverage with a single observation. These instrumental improvements enabled extragalactic multi-transition and multi-molecule surveys at high spatial (${<}$100\,pc) and spectral (${<}$10\,km/s) resolutions \citep[e.g.,][]{Aladro2011,Martin2011,Martin2021,Eibensteiner2022, Li2025}. The work presented in this paper makes use of the unique Submillimeter Array (SMA) capabilities to cover an instantaneous bandwidth of 48\,GHz in the 1.3\,mm atmospheric window {to obtain a wide-band 199--314\,GHz millimeter line survey of M82.} 

\paragraph{The central molecular zone of the starburst M82 --}
The galaxy M82, with a distance of $D{=}3.6\,$Mpc \citep{Freedman1994}, is one of the closest starbursts. Its disk is inclined at $i{=}77^{\circ}{\pm3^{\circ}}$ \citep{Wang2024} {with a position angle of 65$^\circ$ \citep{Mayya2005}}. The total star formation rate (SFR) of M82 is estimated to be ${\sim}9\,M_\odot\,\rm yr^{-1}$ \citep{Strickland2004, Leroy2019}. It hosts a prominent central molecular zone (CMZ), which is illustrated in Fig. \ref{fig:M82_overview}. Its IR luminosity is ${\sim}3\times10^{10}L_\odot$, and in terms of its bolometric luminosity, the nuclear region is 100 times brighter  than the CMZ of the Milky Way \citep{Rieke1980}.   The molecular emission of this central region at 100\,pc scales is dominated by two peaks (or {knots}) to the northeast (NE) and southwest (SW) of the center. Fig. \ref{fig:M82_overview} shows them in the CO emission. They were detected and characterized before (\citealt{Mao2000, Weiss2001, Aladro2011, Chidiac2020, Krieger2021}; we note that the SW knot can further be separated into two distinct knots at ${<}70\,$pc spatial resolution, as also reported by \citealt{Shen1995}, \citealt{Neininger1998}, and \citealt{Chidiac2020}). These molecular lobes are likely connected to the nuclear ring, which consists of warm dust and gas \citep{Nakai1987,Aladro2011}. Numerous studies based on stellar population analyses {\citep[e.g.,][]{deGrijs2001,Sun2005,Suwannajak2024}} and dynamical three-body modeling {\citep[e.g., performing {restricted 3-body} calculations in a time-dependent potential,][]{Brouillet1991,Yun1999}} suggested that the central starburst, fueled by the high amount of molecular gas in the central 1\,kpc region, is merger induced by an interaction with M81 ${\lesssim}500\,\rm Myr$ ago. {Moreover, \citet{Forster2001, Forster2003} reported that a starburst episode occurred ${\sim}5\,$Myr ago predominantly within the circumnuclear ring and along the M82 stellar bar, with the burst in the stellar bar interpreted as bar-driven evolution.}

{\renewcommand{\arraystretch}{1.2}
\begin{table*}
    \caption{Nearby prototypical starbursts.}
    \label{tab:starburst_summary}
    \centering
    \begin{tabular}{c c c c c}
        \hline
        Galaxy & Distance [Mpc] & Starburst Driver & SFR$^{\rm gal}$ [M$_\odot$/yr] & M$_{*}^{\rm gal}$ [M$_\odot$]  \\ \hline \hline
         {\bf M82} & 3.6 & grav. interaction/Bar \citep{Forster2003} & 9 & $10^{10.0}$ \\ \hline 
         NGC253 & 3.5& Bar \citep{Sorai2001} & 4.0 & $10^{10.5}$\\
         IC\,342 & 3.3 & Bar \citep{Boker1996} & 1.75 & $10^{9.8}$\\
         NGC\,4945 & 3.8 & unclear (bar or active galactic nucleus; \citealt{Koornneef1993}) & 4.3 & $10^{10.3}$\\
         \hline
    \end{tabular}
\tablefoot{Distances, galactic SFR, and stellar mass are adopted from z0MGS \citep{Leroy2019}.}
\end{table*}
}
A defining feature of M82 are the iconic super-winds, which are driven by the nuclear starburst. Multiwavelength analyses from the radio to X-ray revealed that the bipolar outflow consists of cool, warm, and hot gas \citep{Lynds1963, Bregman1995, Shopbell1998, Krieger2021,Levy2023,Bolatto2024,Thompson2024, Lopez2025}. In addition, the central region hosts multiple photon-dominated regions (PDRs) that have a high rate of supernovae \citep{GarciaBurillo2002} and from which the bulk of the CO emission originates \citep{Mao2000}. While the nuclear region shows strong cosmic-ray and X-ray emission and M82 does not host an active galactic nucleus, recent studies concluded that the chemistry is mainly driven by the strong UV radiation from massive stars \citep{GarciaBurillo2002,Fuente2006,Fuente2008,Martin2009}. 
The combination of proximity, brightness, and wealth of ancillary data make M82 a prime target in the local Universe for studying the molecular chemistry and its relation to the nature of the starburst.

\paragraph{Differences to other starbursts -- }

The nearby (${<}10$\,Mpc) Universe has a number of other prototypical starburst galaxies, such as IC\,342, NGC253, and NGC\,4945 (see \autoref{tab:starburst_summary}), which each host a nuclear starburst. 
{A key difference compared to M82 is that they are not satellite galaxies (while M82 is a satellite of M81).}
In addition, the likely cause of the starburst in M82 is different, as an older burst (${\sim}$500\,Myr) is likely induced by a past tidal interaction, and the other nuclear starbursts are rather driven by current inflow from a stellar bar {(see the references for starburst driver in \autoref{tab:starburst_summary})}. In addition, we also expect the age of the starburst to affect its chemical composition. {We noted some disagreement with the starburst classification of IC342 in the literature, with some studies classifying it as a starburst while others did not \citep{Downes1992, Aladro2011}. In the following, we refer to IC342 as a nuclear starburst system given its most updated distance, and therefore, infrared luminosity. This classification is further supported by a high star formation rate (SFR) obtained from IR (22$\mu$m) emission \citep{Querejeta2023}}

Comparing the complexity and abundances,{ in terms of measured column densities relative to C$^{34}$S, of species related to photodissociation regions (PDRs), such as CH$_3$C$_2$H, c-C$_3$H$_2$ are reported} to be significantly higher in M82 \citep{Aladro2011}. The low relative strength of particularly complex molecules that are more easily photodissociated suggests the presence of strong UV fields in  M82 that dominate its chemistry \citep{Rieke1980, Aladro2011}. {Hence, M82 seems to be a matured starburst whose current star-forming clusters are feeding and sustaining the photodissociation conditions, while past bursts have depleted much of the dense shielded gas reservoir.}
In contrast, other nearby starbursts are in an earlier evolutionary stage. Bar-driven inflows still replenish the dense molecular reservoir required to sustain star formation. While PDRs are present, cloud-cloud collision-induced shocks also play a major role {(e.g., reported in NGC253 and Maffei 2;  \citealt{Aladro2011a,Harada2021}; or the Galactic center \citealt{Zeng2020}) and mechanical feedback from massive stars \citep[e.g., also relevant in NGC253, ][]{Bolatto2013Natur}.}

\paragraph{Survey overview and goals --}
We provide a description and overview of the M82 199--314 GHz molecular line inventory survey based on SMA observations toward the nuclear ($r{<}500\,$pc) region of M82. A wide-band survey provides a less biased molecular line inventory than individual narrow-band observations. With our SMA observations, we build on and expand previous multiline observations of M82 \citep{Aladro2011, Li2025} and provide a complement to astrochemical surveys of other starburst galaxies (particularly the ALCHEMI survey of NGC253; \citealt{Martin2021}). Consequently, our main science goals and objectives follow those outlined by the ALCHEMI survey:
\begin{enumerate}
    \item {Define a molecular template for extragalactic starburst environments and expand it to merger-driven starbursts}, 
    \item {derive constraints on the physical conditions of the molecular gas}, and 
    \item {investigate the ISM chemical enrichment using isotopic ratios}. 
\end{enumerate}

This paper presents the SMA data and is structured as follows: In Sect. \ref{sec:obs} we give a detailed overview of the observations and discuss the data calibration, imaging, and quality of the derived products. In Sect. \ref{sec:results} we present first results, including the continuum analysis, the CO (isotopolog) line emission variation, and an overview of additional molecular line emission. In Sect. \ref{sec:disc} we then discuss the similarities and differences of the molecular line emission of M82 to other nearby starburst galaxies. Finally, our main conclusions can be found in Sect. \ref{sec:conc}.

%%%%%%%%%%%%%%%%%%%%%%%%%%%%%%%%%%%%%%%%%%%%%%%%%%%%%%%%%%%%%%%%%%%%%
%
%.     Data & Observations
%
%%%%%%%%%%%%%%%%%%%%%%%%%%%%%%%%%%%%%%%%%%%%%%%%%%%%%%%%%%%%%%%%%%%%%

{
\begin{table*}
\caption{Observations.}
\label{tab:obs_summary}
\centering
\begin{tabular}{rlcccccc}
\hline\hline
\multicolumn{2}{c}{Track} & Date & Config. & Tuning (RxA/RxB) & Flux Cal. & $\langle\rm pwv\rangle$ [mm] & On-source time [h] \\
 & & [mm/dd/yy] & & [GHz] & & & \\
\hline
1 &     & 01/05/2022 & COM & 230.5 USB s1 (dual)         & Uranus                    & 1.7 & 5.9 \\
2 &     & 01/24/2023 & SUB & 230.5 USB s1 (dual)         & Uranus                    & 1.3 & 4.0 \\
3 &     & 01/25/2023 & SUB & 290 USB s1 / 220 LSB s1     & Uranus                    & 1.1 & 4.0 \\
4$^\star$ &     & 02/24/2023 & SUB & 303 USB s1 / 258 USB s1     & Uranus, Ceres             & 2.5 & 3.8 \\
\multirow{3}{*}{5} & a & 04/07/2023 & COM & 290 USB s1 / 220 USB s1 & Uranus, Ceres, 3C84      & 4.2 & 6.1 \\
                   & b & 04/09/2023 & COM & 290 USB s1 / 220 USB s1 & Uranus, Ceres            & 3.3 & 5.3 \\
                   & c & 05/02/2023 & COM & 290 USB s1 / 220 USB s1 & Ceres, 0319+415          & 2.0 & 5.7 \\
\multirow{2}{*}{6} & a & 04/29/2023 & COM & 303 USB s1 / 258 USB s1 & Ceres                    & 2.0 & 4.6 \\
                   & b & 05/03/2023 & COM & 303 USB s1 / 258 USB s1 & Ceres, MWC349A           & 2.5 & 4.9 \\
\multirow{2}{*}{7} & a & 02/24/2024 & SUB & 300 USB s1 / 256 LSB s1 & Uranus, Pallas           & 2.2 & 4.5 \\
                   & b & 02/25/2024 & SUB & 300 USB s1 / 256 LSB s1 & Uranus, Pallas           & 3.4 & 4.5 \\
\hline
\end{tabular}
\tablefoot{{$^\star$ Track 4 has significantly different fluxes, likely highlighting issues with the calibration. Therefore, the data from this track were not used for our final science data products.}}
\end{table*}
}
\begin{figure*}
    \centering
    \includegraphics[width=0.9\textwidth]{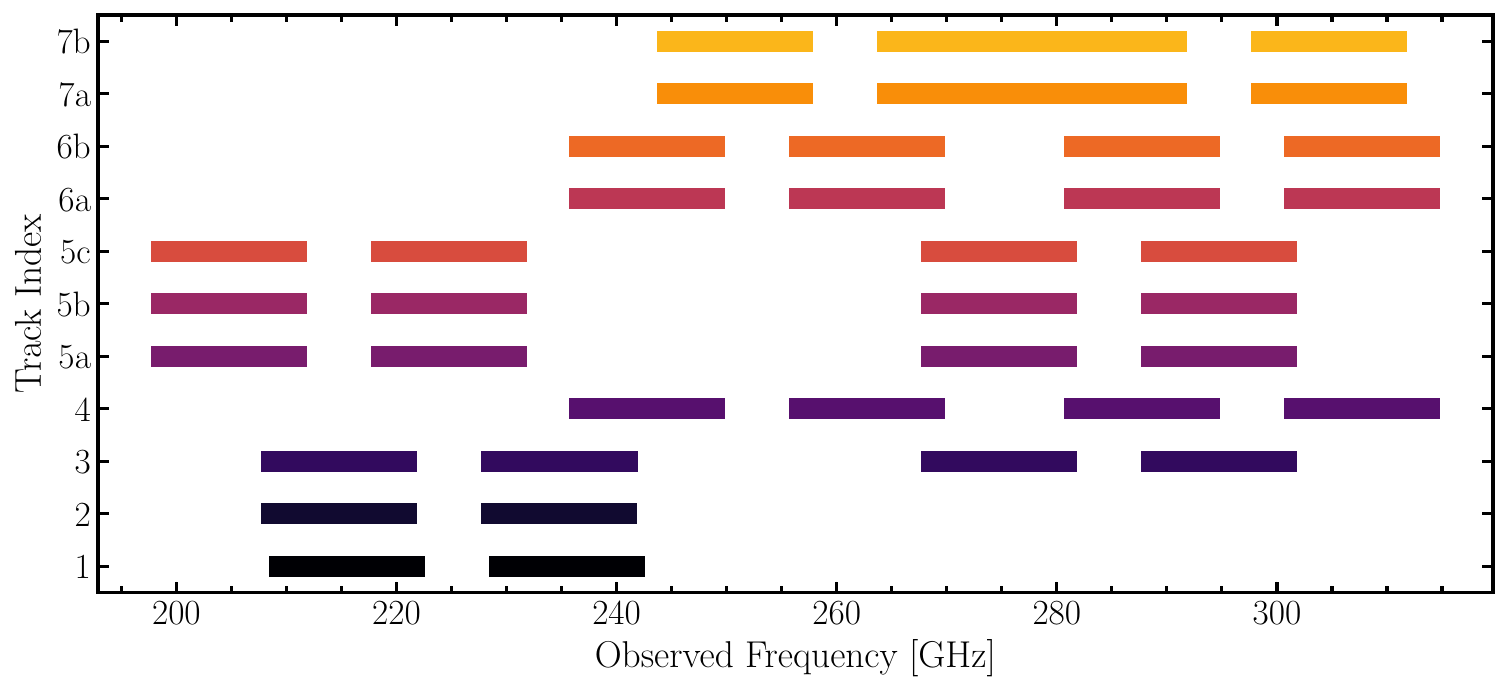}
    \caption{\textbf{Spectral coverage.} The observed tracks (see \autoref{tab:obs_summary}) cover different parts of the ${\approx}199{-}314$\,GHz total spectral coverage. Each band represents the frequency ranges covered. Tracks 1 and 2 were observed using dual tuning. All other tracks have split tuning. For reference, the vertical lines indicate the location of key molecular line transitions, adjusted to the systemic velocity (250\,km/s) of M82.  }
    \label{fig:spectral_coverage}
\end{figure*}

\begin{figure}
    \centering
    \includegraphics[width=0.9\columnwidth]{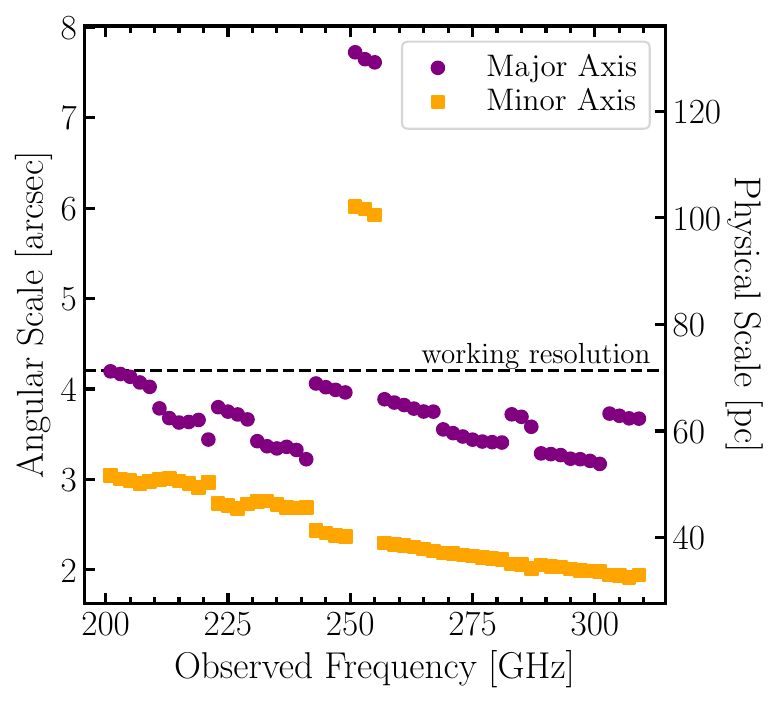}
    \caption{\textbf{Achieved 2\,GHz continuum band spatial resolution.} We imaged the continuum in chunks of 2\,GHz width, combining visibilities from all tracks that partially cover the respective continuum window. The achieved synthesized beam major and minor axis FWHMs are shown using a purple and orange marker, respectively. The imaging was performed as described in Sect. \ref{sec:dataCal}. After the imaging, to combine and homogenize the data when combining all continuum bands for the analysis, we used a common resolution of 4.2$\arcsec$, which corresponds to a spatial scale of ${\sim}70$\,pc (dashed horizontal line). For a small range ({248.8--256.8\, GHz}), we only have track 7 observations, which only included antennas on the inner ring. This resulted in a coarser beam that is represented by the outliers in this panel. }
    \label{fig:resolution}
\end{figure}

\section{Data and observations} \label{sec:obs}
We observed the central ${\sim}$1\,kpc of M82 covering its CMZ using the SMA. This region can be imaged with a single SMA pointing for the frequency range of 199--314\,GHz (the primary beam extent is illustrated in Fig. \ref{fig:M82_overview}). Observations were carried out in 2022--2024 (see Table~\ref{tab:obs_summary}). The total on-source integration time amounts to 53.3\,h. {We release the full spectral observations and data products as part of this publication (see Appendix \ref{app:release}).}

\subsection{Frequency and observational setup}
We aimed for complete coverage of the 199--314\,GHz range at an angular resolution of ${\lesssim}4''$.
We used the SMA \textit{Wideband
Astronomical ROACH2 Machine} (SWARM) correlator for the observations. {The signal processed by SWARM comes from } two independent receivers (RxA and RxB) with each having two 12\,GHz sidebands {and} achieving a channel resolution of 140\,kHz \citep{Primiani2016}. {In combination, the SMA receivers} hence enable simultaneous coverage of 48\,GHz. Therefore, we required four different tuning setups to cover the 199--314\,GHz frequency range. We provide an overview of the individual tracks and their corresponding tuning setups in \autoref{tab:obs_summary}. Furthermore, the spectral coverage is shown in more detail for the individual tracks in Fig. \ref{fig:spectral_coverage}. Apart from the first two tracks, which were carried out in dual mode (meaning receiver A and receiver B are tuned to the same frequency), all remaining observations were carried out using split-tuning\footnote{The reason is that track 1 was part of the SMA 2022 interferometry school observations.}, which means the receivers A and B cover different frequencies. To achieve the required angular resolution, the observations were carried out using the compact (COM) and subcompact (SUB) configurations. Given the different configurations, track-lengths, number of antennas, and position of M82 on the sky, we obtained varying uv-coverage for the individual tracks. We offer more details about the differences of the uv sampling for the different tracks in Appendix \ref{app:UVtracks}, where Fig. \ref{fig:uv_coverage} provides an overview of the uv-coverage per track.  We note that due to missing antennas for track 7a/b, the uv coverage for these measurements is restricted to short baselines in SUB-only configuration, resulting in coarser achievable angular resolutions. This is particularly relevant for the {248.8--256.8\,GHz} frequency window, which is only covered by tracks 7a and 7b.

As a consequence of the varying uv coverage per track and spectral coverage, the synthesized beam size varies. In Fig. \ref{fig:resolution} we show the obtained major and minor axis per 2\,GHz spectral window. For the majority of the spectral range, we find that the beam's FWHM is between 3\arcsec--4\arcsec, corresponding to a physical scale of 50--70\,pc. For the {248.8--256.8 \,GHz} range, which is only covered by tracks 7a and 7b, the spatial resolution achieved is coarser, with a major axis of ${\sim}8\arcsec$ (which corresponds to a physical scale of ${\sim}130\,\rm pc$). Excluding this 8~GHz spectral range, we have a working resolution of $4.2\arcsec$ (${\sim}70$\,pc) for the continuum band data.

All tracks consist of a single pointing centered on \mbox{$\alpha(\rm J2000){=}\rm 09^h{}55^m{}52.7^s$} and  $\delta(\rm J2000){=}+69^\circ{}40\arcmin{}46\arcsec$. 
{The pointing } covers the CMZ of M82 within the primary beam {(using a cut-off of 0.2)}, which spans {depending on the observed frequency}, in terms of FWHM, between $64\arcsec$ (1\,kpc at 200\,GHz) and $42\arcsec$ (700\,pc at 300\,GHz).

\subsection{Data calibration and imaging}
\label{sec:dataCal}
The SMA data calibration and imaging was performed using the Common Astronomy Software Applications \cite[CASA;][]{CASA} package\footnote{CASA version v.6.4.1}. First, the raw SMA data are converted to CASA-readable files (ms files) using the pyuvdata \citep{Hazelton2017} functionalities. We use the SMA data calibration scripts\footnote{\url{https://github.com/Smithsonian/sma-data-reduction/tree/main}} to perform the bandpass, gain, and flux calibration. We manually flag bad channels that, primarily, result from internal interference from the local oscillators. The selected flux calibrators were Uranus, Ceres, Pallas, MWC349A, 3c84,  or 0319+415, depending on availability during the scheduled observation (see \autoref{tab:obs_summary}). For the bandpass, we observed 0319+415, 3c84, or 3c279. As a gain calibrator, we selected 0958+655 (angular separation of 4.1$^\circ$ to M82) and 0841+708 (angular separation of 6.4$^\circ$ to M82). The two gain calibrators had a flux density of ${>}0.5$\,Jy during our observations. To monitor the consistency of the data calibration, we provide a comparison of our derived calibrator source fluxes to historical SMA measurements in Fig. \ref{fig:flux_monitoring}. We found that track 4 has significantly different fluxes, likely highlighting issues with the calibration. Therefore, we did not use observations from this track for our final science data products.

\subsubsection{Continuum} We separated the covered 199-314\,GHz spectral range into 2\,GHz width chunks (which matches the width of the SMA SWARM spectral window). For each 2\,GHz window, we then iterated over the tracks and split out the visibilities that fall within the 2\,GHz band. We then concatenated all corresponding measurement sets and flagged channels where we expect intrinsic line emission. Finally, we used the CASA \texttt{tclean} function to image the continuum data. We used the following cleaning parameters:
\begin{itemize}
    \item Weighting: Briggs with robust=0.5.
    \item Multi-scale (at scales = [0, 1, 3]) cleaning-depth (\texttt{nsigma}): 1$\sigma$
    \item Masking: We use the auto-masking functionality (\texttt{auto-multithresh}). As input for the masking parameters, we used lobe/side-lobe values derived for the ALMA 7m array, which is similar in size and number of antennas to the SMA.
\end{itemize}
We performed a primary beam correction and converted the units of the resulting continuum images to MJy\,sr$^{-1}$.

\subsubsection{CO isotopolog and bright molecular lines} \label{sec:obs_isotop}
 We imaged the bright lines within the covered spectral range separately using the \textit{PHANGS-ALMA imaging pipeline} \citep{Leroy2021}\footnote{\url{https://github.com/akleroy/phangs_imaging_scripts/}}. The transitions imaged in this way include $^{12}$CO, $^{13}$CO, C$^{18}$O (2-1), HCN, HCO$^{+}$, and HNC (3-2). To make the PHANGS pipeline work with SMA data, we added scan intents to mimic the ALMA format.
 The pipeline begins with the staging-process by converting the visibility data to a specified channel width and frequency range, corresponding to channels with and without spectral lines. We imaged each line twice, once with a channel width of 2.5\,km\,s$^{-1}$ and once at 20\,km\,s$^{-1}$. We note that we did not reweight the data (e.g., with statwt) as the SMA's data weights were already calibrated to the system temperature and consequently reflect the measurement uncertainty. The pipeline then proceeded by removing continuum emission and starts the cleaning process using the CASA \texttt{tclean} task in two stages. First, the data were cleaned down to 4$\sigma$ using multi-scale cleaning. The second stage then consisted of a single-scale cleaning. In this stage, the data were cleaned down to  ${\sim}$1$\sigma$. As part of this stage, the pipeline also generated a clean mask based on a watershed algorithm that extracts all connected pixels greater than 2$\sigma$ (which have to be linked to peaks with ${>}4\sigma$). For the final primary beam corrected data products, the pipeline converted the units from Jy\,beam$^{-1}$ to Kelvin.

 \begin{figure}
    \centering
    \includegraphics[width=\columnwidth]{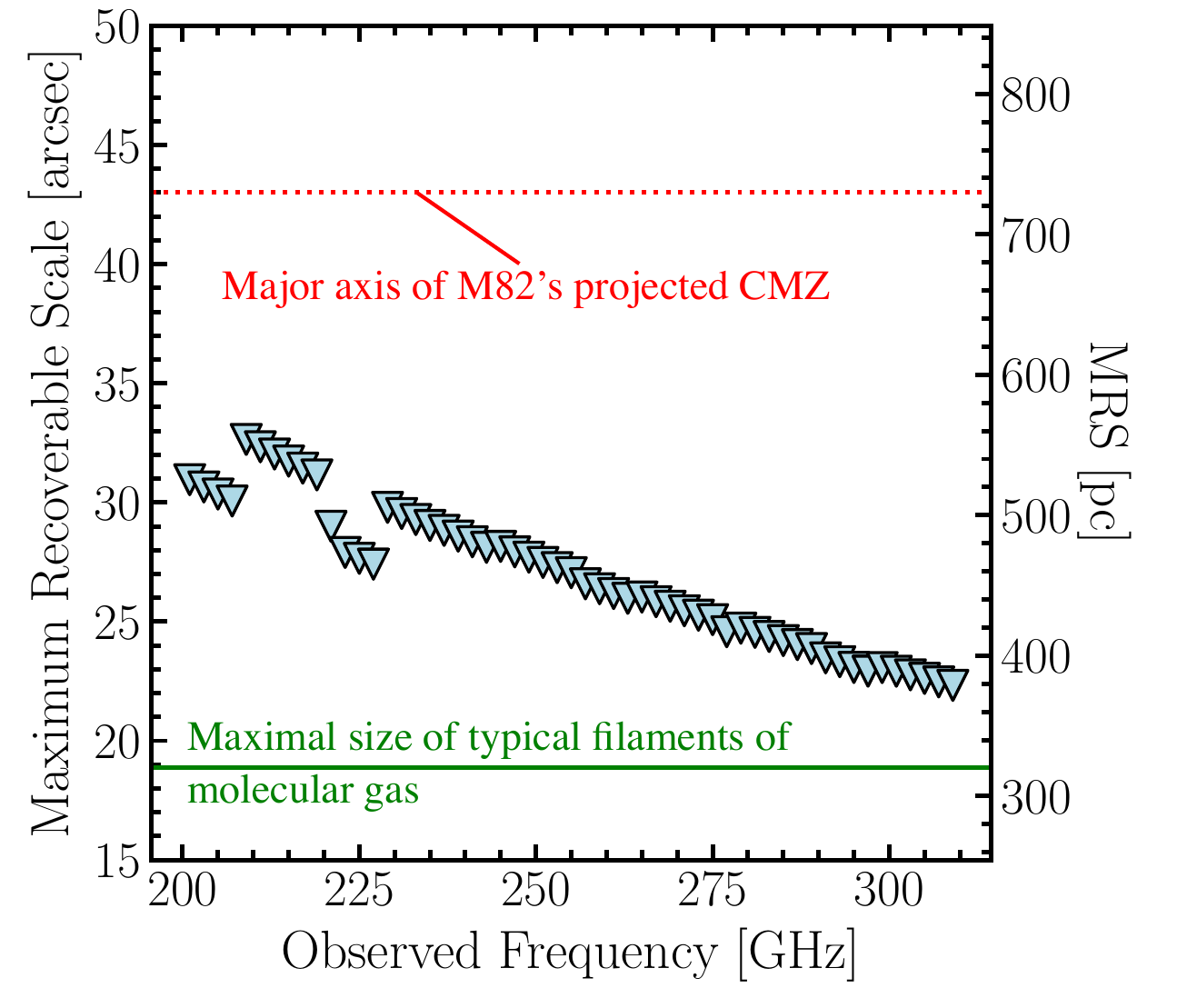}
    \caption{\textbf{Maximum recoverable scales.} Each point represents the maximum recoverable scale (MRS) per 2\,GHz window. This is determined by finding the minimum projected baseline length for all tracks that cover the selected spectral range. For reference, we highlight that we can recover the typical size of molecular gas filaments, as measured by JWST PAH emission, for instance, which have typical lengths of ${\sim}200-300$\,pc \citep[green line;][]{Fisher2025}. We note, however, that given the size of the M82 CMZ (dashed red line), flux filtering is relevant, which is particularly important for the continuum emission.  The lower MRS at ${\sim}$205 and ${\sim}$225 GHz is due to the specific SMA configurations of the tracks that cover these frequencies.}
    \label{fig:mrs}
\end{figure}

\paragraph{Imaging the entire spectral range} 
Finally, we separately imaged the entire spectral range using a channel width of 5\,km\,s$^{-1}$ and 20\,km\,s$^{-1}$ to detect and measure line emission from other, fainter species. We again used the CASA \texttt{tclean} task to perform the imaging. We first divided the data into windows of smaller spectral ranges. For the imaging, we use 2.4\,GHz windows (we construct 2\,GHz windows and then ensure an overlap of 0.2\,GHz on either side of the spectral window since emission lines can fall in the overlap region). We note that this differs from our approach to the imaging of the continuum emission, where we used strict 2\,GHz windows. For each 2.4\,GHz spectral window, we concatenated all tracks that cover this range.
We did not perform a continuum subtraction but directly image the visibilities. We used the Briggs weighting scheme (robust parameter set to 0.5). We then used a higher cycle factor of 5 to ensure a larger number of main cycles and clean to a depth of 4$\sigma$. Where we expect brighter emission lines, we run a second time the \texttt{tclean} task, cleaning deeper to 2$\sigma$. The final data products were then primary beam corrected. The units are Jy\,beam$^{-1}$. We went through these products and provide sub-cubes that include line emission of key molecular species. For these line products we performed a first order continuum subtraction and convert to Kelvin.

\paragraph{A note on zero-spacing correction and missing flux} 
We only have available single-dish observations for parts of the spectral range covered by our SMA observations. Only for the main CO isotopolog lines IRAM 30m telescope data are available {for feathering}. This includes $^{12}$CO(2-1) observations from the HERACLES survey \citep{Leroy2009} and 30m DDT observations (E03-21; PIs are J. den Brok, C. Eibensteiner, and I. Beslic) for the $^{13}$CO(2-1) and \mbox{C$^{18}$O(2-1) lines}.\medskip 

The lack of short-spacing for a large part of the spectral range can lead to spatial filtering of extended emission on size scales larger than the {maximum recoverable scale} (MRS)\footnote{This is also sometimes referred to as the {Largest Angular Scale} (LAS).}.
We estimate the MRS with a simple approximation using the observed wavelength $\lambda$ and the minimum projected baseline length, $B_{\rm min}$,
\begin{equation}
    \theta_{\rm MRS}\left[{\rm rad}\right] \approx 0.6\cdot\frac{\lambda}{B_{\rm min}}.
\end{equation}

We estimate the MRS per 2\,GHz spectral window in Fig. \ref{fig:mrs}. We generally can recover scales up to 600\,pc in size. We note that with this MRS we expect to recover all molecular emission as the typical length of filaments are around 200 -- 300 pc \citep{Fisher2025}. This size scale is indicated by the green line in Fig. \ref{fig:mrs}. Using these SMA interferometric data, \citet{Zhang2025} quantify the effect of missing flux for the CO isotopolog lines where single-dish observations are available. They find that for line emission, the missing flux at 70\,pc scales amounts to ${<}5\%$ for individual sightlines and is, hence, negligible for individual sightline analysis. For the continuum emission however, which per channel arises from the entire disk, filtering effects might be relevant at ${>}50\%$ (see Appendix \ref{app:FluxRecover}), as the CMZ with an apparent diameter of ${\sim}42\arcsec$ exceeds the MRS for certain frequency bands. 

An important caveat is that the MRS depicted in Fig. \ref{fig:mrs} corresponds to an upper limit. Depending on the orientation and morphology of the source and the orientation of uv coverage, too, in this particular direction, the MRS might be lower. We discuss the spectral 2\,GHz windows for which we expect filtering effects to be significant for our continuum detection in more detail in Appendix \ref{app:FluxRecover}. 

 \begin{figure}
    \centering
    \includegraphics[width=\columnwidth]{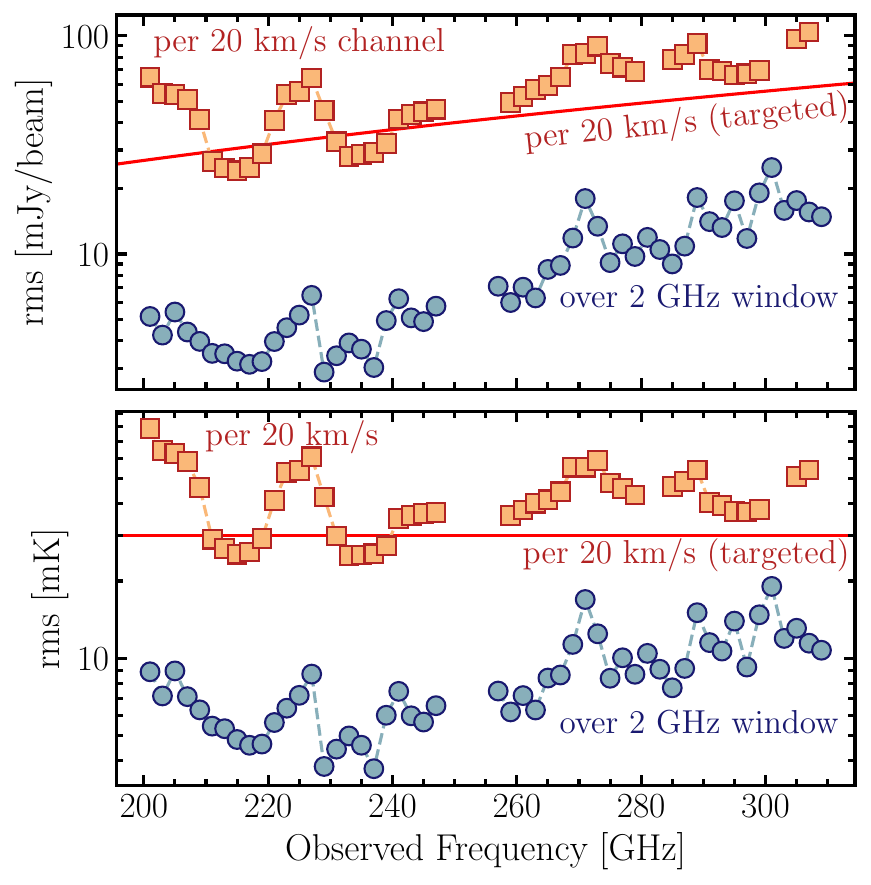}
    \caption{\textbf{Achieved observation sensitivity.} We show the measured rms intensity (top) and equivalent brightness temperature (bottom) noise level. Each point represents the rms per 20 km\,s$^{-1}$ channel for each of the 2.4\,GHz wide cubes (red). The blue points show the rms for the 2\,GHz wide continuum bands. For reference, we illustrate the targeted rms for the spectral line cubes with the red line. }
    \label{fig:rms_noise}
\end{figure}

\subsection{Achieved spectral channel noise}
We illustrate the achieved sensitivity of the SMA continuum and line observations in Fig. \ref{fig:rms_noise}. The rms noise depends on various factors including the length of observations, which is also reflected in the number of tracks that cover a certain frequency range, the atmospheric conditions during the observation, and the spectral and spatial resolution. For the rms calculations, we convolved all observations to our working resolution of 4.2$\arcsec$. At 20\,km\,s$^{-1}$, the sensitivity per spectral band cube is $40^{+15}_{-11}$\,mK, which is slightly above the targeted 30 mK. The continuum sensitivity (for 2\,GHz bandwidth) is $8^{+4}_{-3}$\,mK. The sensitivity is highest around 210--220 and 230--240 GHz (where we have spectral coverage by the largest number of tracks). The sensitivity decreases toward higher frequencies which, to a certain degree, is due to the increase in atmospheric opacity at these frequencies.

\subsection{Data homogenization}
If not stated otherwise, we used the \texttt{PyStructure}\footnote{\url{https://github.com/jdenbrok/PyStructure/}} pipeline code to combine and homogenize the spectral line and continuum data. For details, we refer to the description in \citet{denBrok2022}. The homogenization consisted of convolving all 3D line cubes and 2D bands/maps to a common beamsize and regridding the data to a common half-beam sampled hexagonal grid. Such a {half-beam sampled} hexagonal pattern has a lower oversampling {factor} than {the data commonly sampled on a} Cartesian grid {(with 3--5 pixels per FWHM). We convolved all observations to a common angular resolution of 4.2$''$. Therefore, the resulting hexagonal grid has a grid-spacing of 2.1$''$.} Furthermore, the pipeline also performed a deprojection of the spatial coordinates accounting for the geometry of the galaxy {(inclination, position angle, and distance; see Sect. \ref{sec:intro})} to obtain an estimate of galactocentric radius. We follow \citet{Bolatto2024} for the central coordinates of 09$^{\rm h}$55$^{\rm m}$51$^{\rm s}.$60, 69$^\circ$40$'$45$''$.6 (J2000). We note that this is offset to the position of the 2.2$\mu$m peak which is often quoted in the literature \citep[][whose central position is offset by 3.9$''$, +0.8$''$]{Lester1990}.

The pipeline also postprocessed the 3D data cubes and generated consistent moment maps: For the moment-map generation, the pipeline first determined a mask including channels that are expected to have signal. We used the bright CO isotopolog lines as priors to construct the mask. This relies on  a variation of the method described in \citet{Leroy2021} for the mask. We refer to \citet{denBrok2022} for details on the \texttt{PyStructure} functionalities and methods. 

In short, the 3D data were postprocessed by first calculating the channel rms noise along the spatial and spectral dimensions over the signal-free part of the cube using the \texttt{mad\_std} function from \texttt{astropy}. Using this rms value, the code then selected all voxels that exceed a predefined high and low threshold (4 and 2 times the rms in our case).  To remove noise spikes, channels where their adjacent channels are not significantly detected were removed (i.e., ensuring that at least three consecutive channels are significantly detected). 
Next, the final signal mask was constructed by dilating the high S/N threshold into adjacent voxels that are contained within the lower S/N mask. As a last step, the signal mask was further extended along the spectral axis by 10 km\,s$^{-1}$ in each direction. This mask is applied to all line emissions when calculating the integrated and peak brightness temperatures. 
The error and uncertainty were computed using the standard deviation of the line-free part of the spectrum per sightline for each molecular line emission. 
For the moment-1 and moment-2 however, a stricter (i.e., a higher S/N threshold of 5) mask was determined for each line separately to ensure that noise effects did not dominate the moment calculations. 
%%%%%%%%%%%%%%%%%%%%%%%%%%%%%%%%%%%%%%%%%%%%%%%%%%%%%%%%%%%%%%%%%%%%%
%
%.     Results 
%
%%%%%%%%%%%%%%%%%%%%%%%%%%%%%%%%%%%%%%%%%%%%%%%%%%%%%%%%%%%%%%%%%%%%%

\begin{figure}
    \centering
    \includegraphics[width=1\columnwidth]{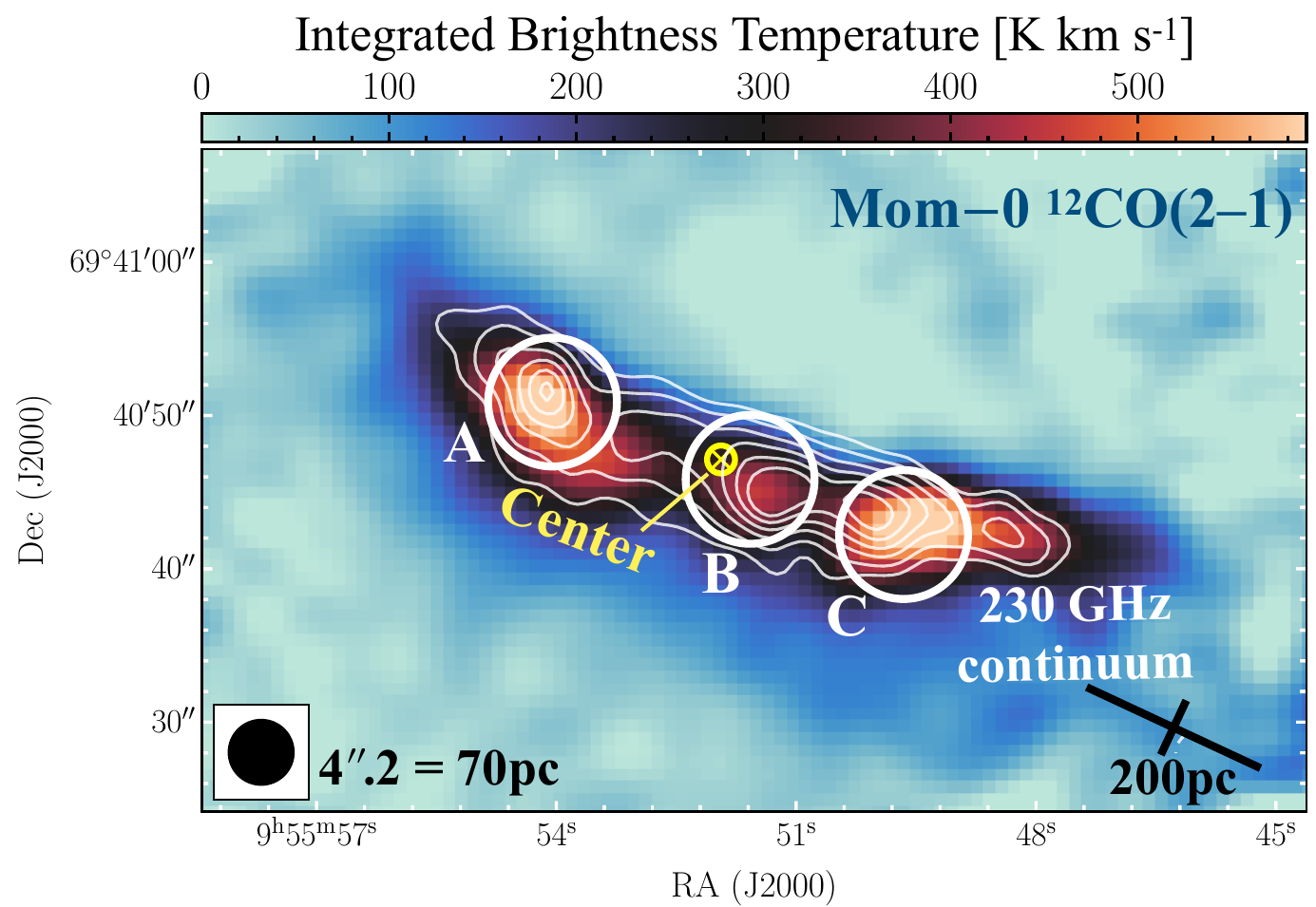}
    \caption{\textbf{SMA 230\,GHz observations.} The figure presents $^{12}$CO(2-1) moment-0 map obtained from the SMA observations presented in paper. The white contours mark the 232-234\, GHz. Contours are drawn upwards from $3\sigma$: $9$,$18$,$27$,$36$, $45$, and $54$ mJy/beam. The yellow marker highlights the M82 center position we adopted (09$^{\rm h}$55$^{\rm m}$51$^{\rm s}.$60, 69$^\circ$40$'$45$''$.6; adopted from \citealt{Bolatto2024}). {The white circles present the 8.4$''$ wide aperture used to extract the line emission measurements for the three knots.} For reference, the cross in the lower right corner indicates 200\,pc physical scale along the major and minor axes of M82. }
    \label{fig:M82_illustration}
\end{figure}

\section{Results} \label{sec:results}

{\renewcommand{\arraystretch}{1.4}
\begin{table}
    \caption{Morphological features in the central region of M82.}\label{tab:Regions}
    \centering
    \begin{tabular}{lccc}
    \hline \hline 
    Label&Central Coordinate$^{(a)}$&$T^{\rm peak}_{^{12}\rm CO(2-1)}$&$M_{\rm mol}^{(b)}$\\
    & [$^\circ$,$^\circ$] &[K]& [$10^7M_{\rm \odot}$]\\\hline

A & 148.9649, 69.6794 & $19.99\pm0.06$& 2.0\\
B & 148.9752, 69.6808 & $15.08\pm0.03$ & 1.8\\
C & 148.9569, 69.6784 & $22.22\pm0.03$  & 2.2\\ \hline
%all$^{(d)}$ & -- & $22.22\pm0.03$ & 56 & 17\\\hline
\end{tabular}

\tablefoot{
See Fig. \ref{fig:M82_illustration} for the location of the three {knots}.\\
\tablefoottext{a}{Center coordinate of the circular aperture with a diameter of 8.4$''$ used to extract the line emission measurement.}\\
\tablefoottext{b}{Molecular gas mass assuming a conversion factor of 1\,$M_\odot\,\rm pc^{-2}(K\,km\,s^{-1})^{-1}$}
}
\end{table}
}

\begin{figure*}
    \centering
    \includegraphics[width=1\textwidth]{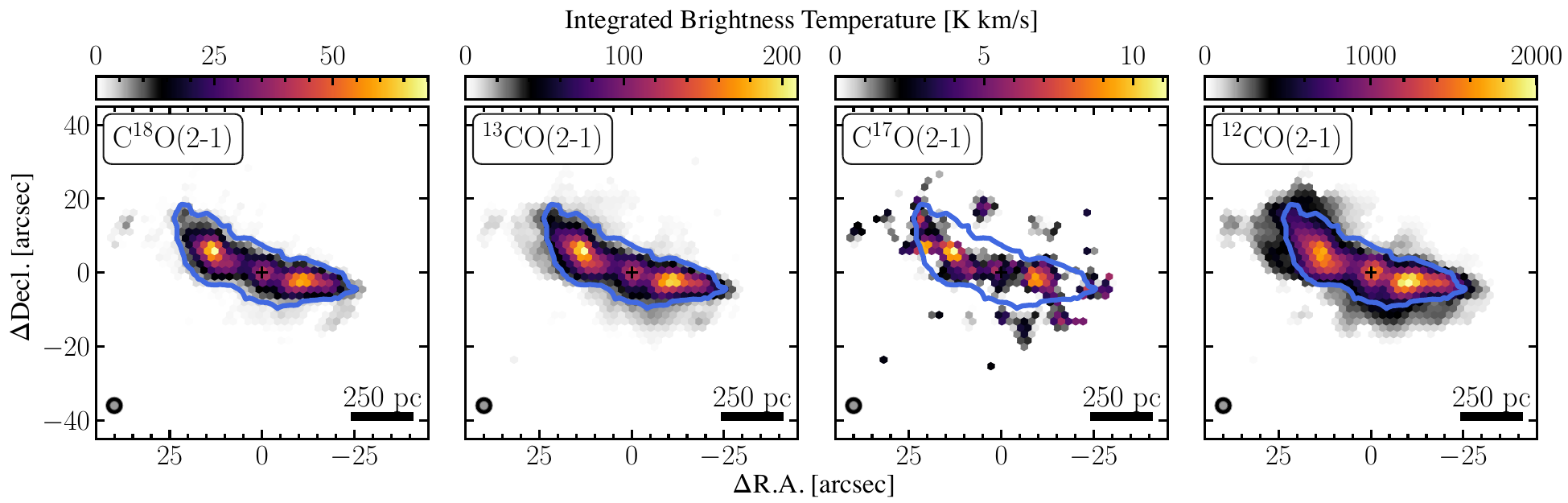}
    \caption{\textbf{CO isotopologs mapped as part of the M82 SMA survey.} The 199--314 GHz frequency range includes a number of relatively bright CO isotopolog lines. We present the four brightest CO isotopolog lines that are covered with our SMA observations. We convolve all observations to the working resolution of 4.2$\arcsec$ (${\sim}$70\,pc), as indicated by the circle in the lower left of each panel. The panels are ordered from left to right with increasing rest-frequency of the CO isotopolog line. In each panel the blue contour shows the region we define as the molecular disk. This is determined by where the C$^{18}$O(2-1) emission line is detected at more than 5$\sigma$.}
    \label{fig:CO_isotopologue_maps}
\end{figure*}

The SMA observations we analyzed span the full spectral frequency range from 199--314\,GHz. We separate the spectral scan into continuum products (Sec.~\ref{sec:cont}), extracted from 2\,GHz windows after masking spectral line emission within each window, and spectral line products (see Sec.~\ref{sec:CO} and \ref{sec:otherLine}). 

Our analysis focuses on the emission from the central region, which, at ${\sim}$4$''$ angular resolution, exhibits three prominent features in CO emission, hereafter referred to as {knots} (labeled A, B, and C; see Fig. \ref{fig:M82_illustration}). These positions have been identified in previous studies (e.g., A$\rightarrow$E1, B$\rightarrow$E2, and C$\rightarrow$W2 following \citealt{Ginard2015}). We structure our analysis around these three knots, where $A$ and $C$ trace the molecular ring, while $B$ marks the central nuclear region. 
{In the subsequent analysis, we derive measurements for these three knots by taking an 8.4$''$ (i.e., two beams) size aperture centered on the $^{12}$CO(2-1) peak, corresponding to an area of ${\sim}5\times10^3$ pc$^{2}$.}
These knots do not represent individual objects, however, but resolve into more complex molecular cloud structures at higher angular resolution, as evidenced by previous observations \citep[e.g.,][]{Shen1995}.

\subsection{Continuum emission}
\label{sec:cont}
Figure \ref{fig:M82_illustration} shows
the 232--234\,GHz continuum  emission, overplotted on the $^{12}$CO(2-1). At 4$''$ resolution, we measure flux densities of up to 55\,mJy/beam (for the 232--234\,GHz continuum). Morphologically, the continuum emission also shows multiple knots. We note, however, that knot $C$ does not overlap with a peak in continuum, which is offset by 4$''$. Knot $A$ and $B$ on the other hand do overlap with the continuum emission peak.

Our continuum observations span the full 199--314\,GHz range. However, a challenge is the issue of missing flux, which particularly affects the continuum emission, since the disk extends beyond the maximum recoverable scale. In Appendix \ref{app:FluxRecover} we provide a conservative estimate of the degree of flux recovery, and find that for the continuum, ${>}$50\% of the flux might be missing. This mainly affects certain configurations only, preventing a robust assessment of the spectral index, for instance. Therefore, we refer the continuum analysis to a dedicated future study.
\subsection{CO isotopolog line emission}
\label{sec:CO}
The 199--314 GHz frequency range is similar to part of the coverage of ALCHEMI \citep[targeting the CMZ of the other archetypical starburst NGC253;][]{Martin2021} and includes key CO isotopolog line transitions, such as $^{12}$CO, $^{13}$CO, and C$^{18}$O (2-1), which are regularly imaged at GMC scales in nearby galaxies \citep[e.g.,][]{Teng2023, Liu2023, denBrok2025_M51}. In addition, we detect the  C$^{17}$O(2-1) transition significantly toward several positions in M82. Figure \ref{fig:CO_isotopologue_maps} presents the moment-0 maps of the four brightest CO isotopolog lines within the 199--314 GHz frequency window. The three bright knots in the central molecular disk are evident in each of the lines. We complement this analysis with the 1-0 transition lines of $^{12}$CO, $^{13}$CO, and C$^{18}$O observed with NOEMA \citep[project ID W18BY;][]{Krieger2021}. We note that apart from C$^{17}$O(2-1), the data have been zero-spacing corrected using available IRAM 30m observations. {(see Sect. \ref{sec:obs_isotop})}. We expect, however, the effect of missing flux for the isotopologs to be limited (${\lesssim}5\%$ on a sightline basis), as demonstrated in \citet{Zhang2025}. 

\begin{figure}
    \centering
    \includegraphics[width=.95\columnwidth]{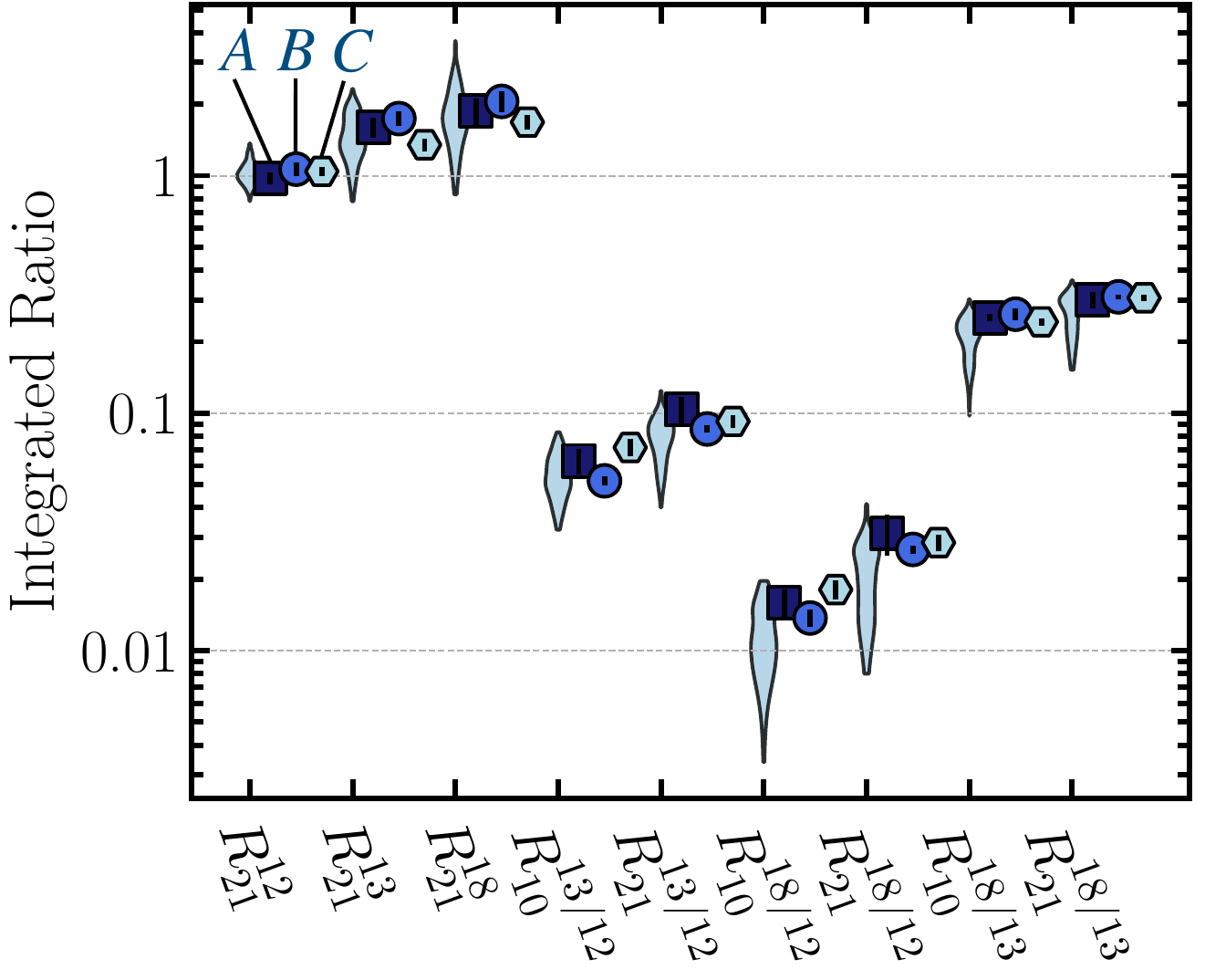}
    \caption{\textbf{CO isotopolog line ratio distribution.}  The individual violins show the distribution of line ratio measurements for sightlines within the central molecular region, as defined by the area where we have significant C$^{18}$O(2-1) line emission (see blue contours in Fig. \ref{fig:CO_isotopologue_maps}). The markers show the median value derived for the three knots as defined in Table \ref{tab:Regions}.}
    \label{fig:ratio_summary}
\end{figure}

{\renewcommand{\arraystretch}{1.4}
\begin{table}
    \caption{CO isotopolog line ratio across the central molecular region.  }\label{tab:ratio_results}
    \centering
    \begin{tabular}{lcccccc}
    \hline \hline 
    Ratio&{$\langle R\rangle$}&{$\langle R \rangle_{\rm sum}$}&{$\sigma_{\rm scatter}$} & {$\langle R\rangle_A$} & {$\langle R\rangle_B$} & {$\langle R\rangle_C$}\\
    & & & [dex]\\\hline

$R^{12}_{21}$ & $1.02$ & $1.03$ & $0.07$ & 0.95 &1.03 &  0.98\\ 
$R^{13}_{21}$ & $1.6$ & $1.5$ & $0.12$ &  1.5 & 1.8 & 1.4 \\ 
$R^{18}_{21}$ & $1.9$ & $1.8$ & $0.19$ &  1.8 &2.1 & 1.9\\ \hline
$R^{13/12}_{10}$ & $0.06$ & $0.06$ & $0.08$ &0.07& 0.05& 0.07 \\ 
$R^{13/12}_{21}$ & $0.10$ & $0.10$ & $0.07$ &  0.10 & 0.09 &0.09\\ 
$R^{18/12}_{10}$ & $0.01$ & $0.02$ & $0.16$ &  0.03 & 0.02 &0.02\\ 
$R^{18/12}_{21}$ & $0.03$ & $0.03$ & $0.10$ &  0.03& 0.03 &0.03\\ 
$R^{18/13}_{10}$ & $0.25$ & $0.25$ & $0.10$ &  0.25 & 0.27 &0.24\\ 
$R^{18/13}_{21}$ & $0.30$ & $0.30$ & $0.06$ &  0.30 &0.31 & 0.32\\ \hline
$R^{17/12}_{21}$ & $0.004$ & $0.004$ & $0.40$ &  0.005 & ${<}$0.002 &0.004  \\ 
$R^{17/13}_{21}$ & $0.04$ & $0.04$ & $0.40$ &  0.04 & ${<}$0.03 &0.05\\ 
$R^{17/18}_{21}$ & $0.1$ & $0.09$ & $0.41$ & 0.1 & ${<}$0.08 & 0.1\\ \hline
\end{tabular}

\tablefoot{
Ratios computed using SMA (this study) and NOEMA \citep{Krieger2021} observations.
}

\end{table}
}
\subsection{CO line ratios}
The CO isotopolog line ratios capture to various degrees changes in the underlying physical and chemical molecular gas conditions, depending on whether the lines are optically thin, optically thick, and whether the ratio consists of different transitions. For a particular sightline, we determine the ratio by dividing the integrated intensities (convolved to a common angular resolution) measured in units $\rm K\,km\,s^{-1}$:
\begin{equation}
    R^{\rm line\,1/line\,2}_{JJ'} = \frac{W_{\rm line\,1}\,[\rm K\,km\,s^{-1}]}{W_{\rm line\,2}\,[\rm K\,km\,s^{-1}]}
\end{equation}
{To satisfy the detection criteria, we require that the emission line in the numerator and denominator are detected at ${>}3\sigma$.}
We adopt the notation from \citet{denBrok2025_M51} to indicate which spectral lines are used for a given line ratio. In this notation, the superscript denotes the CO isotopolog species, while the subscript specifies the relevant transition(s). For a transition ratio within a single species, the superscript consists of a single number representing the CO isotopolog, and the subscript indicates the upper rotational quantum numbers $J_{\rm upper}$ for the two transitions. Conversely, when comparing the same transition across different species, the superscript lists the two CO isotopologs, and the subscript remains fixed, indicating the specific transition. For example, $R_{21}^{12}$ refers to the $^{12}$CO(2-1)/(1-0) intensity ratio. And in contrast, $R_{10}^{13/12}$ is short-hand for the $^{13}$CO/$^{12}$CO(1-0) intensity ratio.

We use two different methods to describe the overall line ratio distribution across a predefined region: (1) take the median ratio of all sightlines, or (2) take the ratio of the sum of intensities of all relevant pixels. For a given region $\mathcal{A}$, we denote these ratios as follows:
\begin{equation}
    \langle R \rangle = {\rm med}_{i\in\mathcal{A}}\left(R_i\right) \ \ \ {\rm and} \ \ \langle R  \rangle_{\rm sum} = \frac{\sum_{i\in\mathcal{A}} W_i^{\rm line\,1}}{\sum_{i\in\mathcal{A}}W_i^{\rm line\,2}}.
\end{equation}
In the following analysis, $\mathcal{A}$ denotes the central molecular region as defined by the region of significant C$^{18}$O(2-1) emission (see the {blue} contour in Fig. \ref{fig:CO_isotopologue_maps}). We present an overview of the line ratio distribution for the individual pixels within the central molecular region in Fig. \ref{fig:ratio_summary}. In addition, \autoref{tab:ratio_results} provides the measured median, the ratio of the sum of intensities, and the scatter (i.e., standard deviation) in dex.

{\renewcommand{\arraystretch}{1.3}
\begin{table}
    \caption{Literature overview of extragalactic CO excitation values.}
    \label{tab:lit_co_excitation}
    \centering
    \begin{tabular}{
        l
        >{\raggedright\arraybackslash}m{3.2cm}
        >{\centering\arraybackslash}m{2.5cm}
        c
    }
    \hline \hline
    Ratio & Context & Reference & Value\\
    \hline

    \multirow{6}{*}{$R^{12}_{21}$}
    & \multirow{6}{*}{Galaxy Disks}
    & \citet{denBrok2021}
    & \multirow{6}{*}{${\sim}0.65$}\\
    & & \citet{Leroy2022}\\
    & & \citet{denBrok2023b}\\
    & & \citet{Keenan2024}\\
    \hline

    $R^{12}_{21}$
    & Galaxy Centers
    & \citet{Saintonge2017}
    & ${>0.8}$\\
    \hline

    $R^{12}_{21}$
    & Center M82 (at 500\,pc)
    & \citet{Weiss2005}
    & ${>1}$\\
    \hline

    \multirow{2}{*}{$R^{12}_{21}$}
    & Center (at ${\sim}$100\,pc) of NGC3351, 3627, 4321
    & \citet{Teng2022}
    & \multirow{2}{*}{${\sim}1$}\\
    & & \citet{Teng2023}\\
    \hline

    $R^{13}_{21}$
    & NGC 2623 (at ${>}$500\,pc)
    & \citet{Sliwa2017}
    & 1--2\\
    \hline \hline

    \end{tabular}
\end{table}
}

\subsubsection{CO excitation} The $R_{21}^{12}$, $R_{21}^{13}$, and $R_{21}^{18}$ ratios trace the excitation conditions as we contrast emission from different rotational $J$ transitions. All three ratios are enhanced when compared to the values we commonly find in nearby galaxies (see Table \ref{tab:lit_co_excitation}). We also find variation across the three knots, with knot B showing a consistent higher value. For knot C, the value is slightly higher than knot A for $R_{21}^{12}$, while it's lower for $R_{21}^{13}$ and $R_{21}^{18}$. {The elevated ratios in knot B may be associated with the stronger stellar radiation field in the nuclear region. In contrast, the differences in knot C may reflect a combination of variations in the radiation field and line opacity, although the ratios alone do not allow us to disentangle these effects.}

For reference from previous CO excitation studies, at various scales the  extragalactic $R_{21}^{12}$ line ratio is commonly measured at ${\sim}0.65$ across galactic disks \citep{denBrok2021, Leroy2022, denBrok2023, Keenan2024} and at ${\sim}0.8$ towards galaxy centers \citep{Saintonge2017,denBrok2023}. For $R_{21}^{12}$, we find even higher values ${>}1$ across M82's CMZ. Such elevated $R_{21}^{12}$ values are consistent with previous measurements in M\,82 \citep{Weiss2005} and are more commonly found in galaxy centers. For example, at ${\sim}100\,\rm pc$ resolution, \citet{Teng2022,Teng2023} measure ratios of ${\sim}1$ for the nuclear region of NGC\,3351, NGC\,3627, and NGC\,4321, all of which show enhanced star formation activity. Similarly, using Planck, \citet{Rosenberg2014} also find line ratios of unity for the central region of the other archetypical nearby starburst NGC\,253. Elevated CO excitation ratios in starbursts and galaxy centers are generally consistent with hotter or denser gas {\citep[following from simple non-LTE excitation modeling argumentation;][]{Narayanan2014, Leroy2022}}. These extreme (i.e., hotter and/or denser molecular gas) conditions are also observed within our own Milky Way's central molecular zone \citep[e.g.,][]{Ao2013,Ginsburg2016}. 
The consistently high values across M82's CMZ are therefore consistent with molecular gas that is hotter {and/or} denser than in normal disks, placing M82 among the highly excited environments found in intense starbursts and galaxy centers. {However, we again note that the observed ratios alone do not uniquely establish higher temperatures or densities, since they also depend on optical depth and beam filling factor.}

{\renewcommand{\arraystretch}{1.4}
\begin{table*}
    \caption{Literature overview of extragalactic CO isotopolog ratio values. }\label{tab:lit_co_isotop}
    \centering
    \begin{tabular}{l c c c}
    \hline \hline 
    Ratio & Context&Reference & Value\\\hline
\multirow{3}{*}{$R_{10}^{13/12}$}& Galaxy Centers (kiloparsec-scale) & \citet{Israel2020} & 0.08 \\
& ALMA VERTICO & \citet{Davis2025} & 0.1\\
& M51 & \citet{denBrok2022} & 0.15
\\\hline
\multirow{2}{*}{$R_{21}^{13/12}$} & Galaxy Centers (kiloparsec-scale) & \citet{Israel2020} & 0.09\\ 
& Center NGC3627 & \citet{Teng2023} & 0.1
\\\hline
\multirow{2}{*}{$R_{10}^{18/12}$} & M51 & \citet{denBrok2022} &0.03\\
& ULIRGs & \citet{Brown2019} & ${\sim}$0.02\\\hline
\multirow{3}{*}{$R_{10}^{18/13}$} & M51 & \citet{denBrok2022} & 0.23\\
& NGC253 & \citet{Martin2019} & 0.25\\
&  Nearby Galaxy Sample & \citet{JDonaire2017} & 0.17 \\\hline
$R_{10}^{17/18}$ & NGC253 & \citet{Martin2019} & ${\sim}$0.17\\
\hline\hline

\end{tabular}
\end{table*}
}

\begin{table*}
\caption{Line detections in the 199--314\,GHz window.}
\label{tab:line_summary}
\centering
\begin{tabular}{llcccccc}
\hline\hline
& Name & Species & Transition & Rest frequency\tablefootmark{a} [GHz] & $E_u/k_B$\tablefootmark{a} [K] & $A_{ul}$\tablefootmark{a} [s$^{-1}$] & $g_u$\tablefootmark{a} \\
\hline
\multirow{4}{*}{1 atom} & \multirow{4}{*}{Hydrogen} & \multirow{4}{*}{H} & 31$\alpha$ & 210.501 &    \multicolumn{3}{c}{\multirow{4}{*}{radio recombination lines}}\\
                        &                           &                   & 30$\alpha$ & 231.901 &  &  & \\
                        &                           &                   & 29$\alpha$\tablefootmark{b} & 256.302 &  &  & \\
                        &                           &                   & 28$\alpha$ & 284.251 &  &  & \\
\hline
\multirow{12}{*}{2 atoms} & \multirow{4}{*}{Carbon monoxide} & $^{12}$CO & 2--1 & 230.538 & 16.60 & $6.9\times10^{-7}$ & 5\\
                          &                                   & $^{13}$CO & 2--1 & 220.399 & 15.87 & $6.0\times10^{-7}$ & 10\\
                          &                                   & C$^{18}$O & 2--1 & 219.560 & 15.81 & $6.0\times10^{-7}$ & 5\\
                          &                                   & C$^{17}$O & 2--1 & 224.714 & 16.18 & $6.4\times10^{-7}$ & 30 \\
                          & \multirow{3}{*}{Carbon monosulfide} & \multirow{2}{*}{CS} & 5--4 & 244.936 & 35.26 & $2.9\times10^{-4}$ & 11\\
                          &                                       &                  & 6--5 & 293.912 & 49.40 & $5.2\times10^{-4}$ & 13\\
                          &                                       & C$^{34}$S        & 5--4 & 241.016 & 34.70 & $2.8{\times}10^{-4}$ & 11 \\
                          & \multirow{3}{*}{Cyano radical}       & \multirow{3}{*}{CN} & 3/2--3/2 & 226.333 & \multicolumn{3}{c}{\multirow{3}{*}{hyperfine lines }} \\
                          &                                       &                    & 3/2--1/2 & 226.658 &  \\
                          &                                       &                    & 5/2--3/2 & 226.876 &  \\
                          & \multirow{2}{*}{Nitric oxide}                       & \multirow{2}{*}{NO} & 5/2$_{7/2^-}$--3/2$_{5/2^+}$& 250.437 & 19.23 & $1.8{\times}10^{-6}$ & 8     \\
                          & & & 5/2$_{7/2^+}$--3/2$_{5/2^-}$ & 250.796 & 19.28 & $1.8{\times}10^{-6}$ & 8 \\
                          & Sulfur monoxide                      & SO                 & 6$_5$--5$_4$ & 219.949 & 35.21 & $1.3\times10^{-4}$ & 13 \\
\hline
\multirow{5}{*}{3 atoms} & Ethynyl & C$_2$H & 3--2 & 262.006 & \multicolumn{3}{c}{hyperfine lines } \\
                         & Hydrogen cyanide & HCN & 3--2 & 265.886 & 25.52 & $8.4\times10^{-4}$ & 21 \\
                         & Formyl cation & HCO$^+$ & 3--2 & 267.558 & 25.68 & $1.5\times10^{-3}$ & 7 \\
                         & Hydrogen isocyanide & HNC & 3--2 & 271.981 & 26.11 & $9.3\times10^{-4}$ & 7\\
                         & Diazenylium & N$_2$H$^+$ & 3--2 & 279.512 & 26.11 & $1.3\times10^{-3}$ &63 \\
\hline
\multirow{7}{*}{4 atoms} & \multirow{7}{*}{Formaldehyde} & \multirow{7}{*}{H$_2$CO} & 3$_{1,3}$--2$_{1,2}$ & 211.210 & 32.06 & $2.3\times10^{-4}$ & 21
\\
                         & & & 3$_{0,3}$--2$_{0,2}$ & 218.222 & 21.0 & $2.8\times10^{-4}$ & 7 \\
                         & & & 3$_{2,2}$--2$_{2,1}$ & 218.476 & 68.1 & $1.6\times10^{-4}$ & 7 \\
                         & & & 3$_{2,1}$--2$_{2,0}$ & 218.760 & 68.1 & $1.6\times10^{-4}$ & 7 \\
                         & & & 3$_{1,2}$--2$_{1,1}$ & 225.697 & 33.4 & $2.8\times10^{-4}$ & 21 \\
                         & & & 4$_{1,4}$--3$_{1,3}$ & 281.526 & 45.6 & $5.9\times10^{-4}$ & 27 \\
                         & & & 4$_{1,3}$--3$_{1,2}$ & 300.837 & 47.89 & $7.2\times10^{-4}$ & 27 \\

\hline
\multirow{4}{*}{5 atoms} & \multirow{4}{*}{Cyclopropenylidene} & \multirow{4}{*}{c-C$_3$H$_2$} & 3$_{3,0}$--2$_{2,1}$ & 216.279 & 19.47 & $2.6\times10^{-4}$ & 21 \\
                         & & & 6$_{0,6}$--5$_{1,5}$ & 217.822 & 38.61 & $5.4\times10^{-4}$ & 13 \\
                         & & & 5$_{1,4}$--4$_{2,3}$ & 217.940 & 35.42 & $4.0\times10^{-4}$ & 33 \\
                         & & & 7$_{0,7}$--6$_{1,6}$ & 251.314 & 50.67 & $8.5\times10^{-4}$ & 45\\
\hline
6 atoms & Methanol &CH$_3$OH & 3$_1$ -- 3$_0$ & 305.474 & 28.58 & $3.3{\times}10^{-4}$ & 28\\ \hline
\multirow{7}{*}{7 atoms} & \multirow{7}{*}{Methyl acetylene} & \multirow{7}{*}{CH$_3$C$_2$H} & 12--11 & 205.077 &\multicolumn{3}{c}{\multirow{7}{*}{blended lines}}  \\
                         & & & 13--12 & 222.167 & & & \\
                         & & & 14--13 & 239.252 & & & \\
                         & & & 15--14 & 256.337 & & & \\
                         & & & 16--15 & 273.420 & & & \\
                        & & & 17--16 & 290.502 & & & \\
                        & & & 18--17 & 307.583  & & & \\
                         
\hline
\end{tabular}
\tablefoot{
\tablefoottext{a}{Values adopted from the Cologne Database for Molecular Spectroscopy (CDMS).}
\tablefoottext{b}{The H29$\alpha$ emission line overlaps with the brighter CH$_3$C$_2$H(15--14) line and is not separately detected.}
}
\end{table*}
\begin{figure*}
    \centering
    \includegraphics[width=\textwidth]{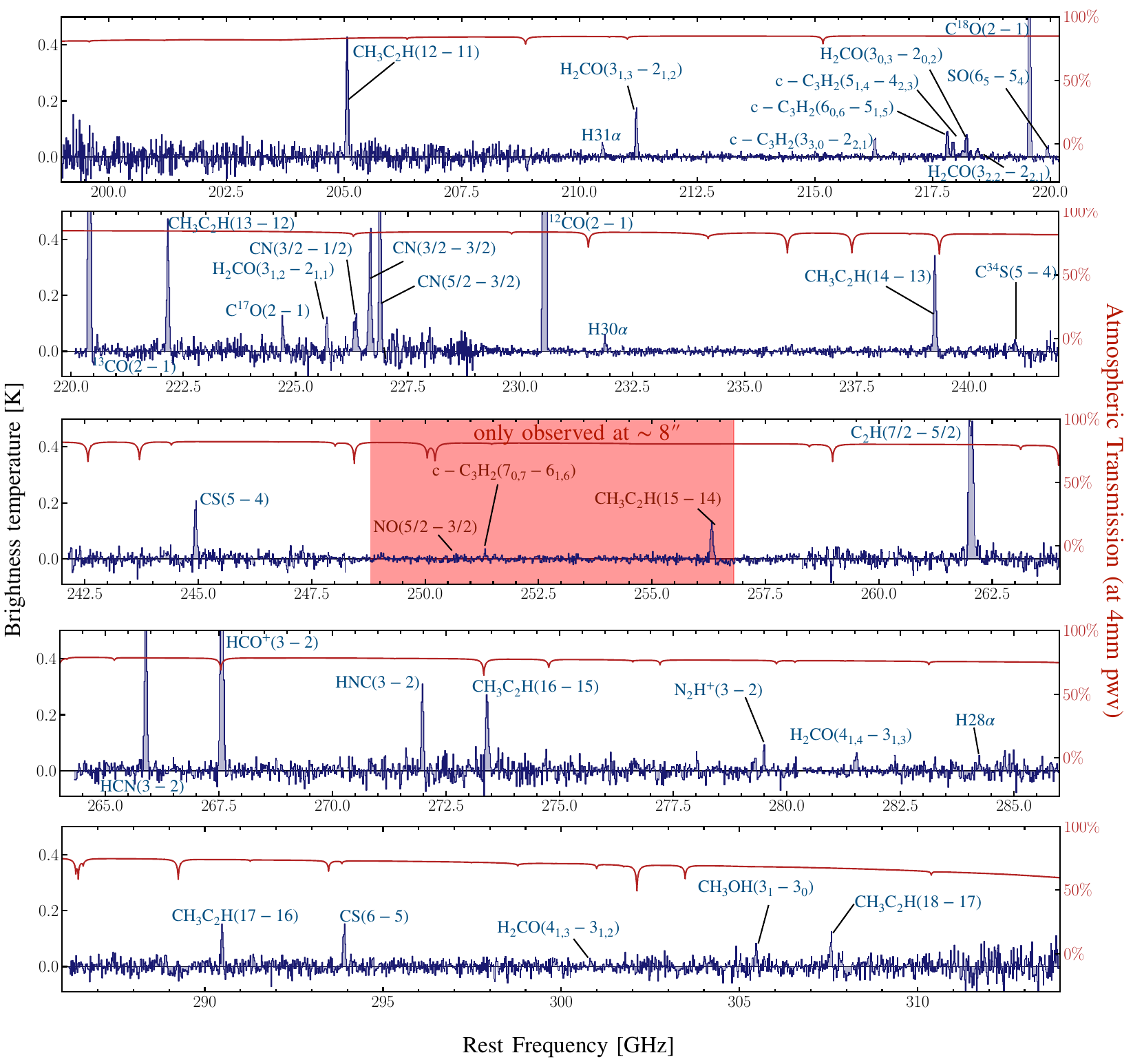}
    \caption{\textbf{Overview of the 199--314 GHz spectral line coverage.}  The spectrum, corrected for the M82 redshift, has been extracted from position A in M82. {All images have been convolved to a circularized beam at the working resolution of 4.2$''$ (except for the {248.8--256.8\,GHz} range, for which only observations at 8$''$ are available)}. Labels indicate the significantly detected lines.  For reference, the red line across the panels indicates the atmospheric transmission at a precipitable water vapor (pwv) of 4mm (shifted to match the correction of the spectrum by M82's redshift) calculated with \texttt{CASA}. While 4mm corresponds to the requested maximum pwv for the SMA observations, the actual conditions varied generally between ${\sim}1-4$mm (see \autoref{tab:obs_summary}). For reference, Fig. \ref{fig:rms_noise} provides an overview of the rms noise per 20km/s channel. }
    \label{fig:spec_analysis}
\end{figure*}

While the $R_{21}^{12}$ ratio is around unity, we find that the $^{13}$CO and C$^{18}$O transition excitation ratios (i.e., $R^x_{21}$) exceed unity. Under simple LTE assumptions {(and similar excitation and filling factors for the low-$J$ transitions of each isotopolog)}, we expect such a behavior if the line emission remains optically thin, in which case the excitation ratio is expected to approach the ratio of the frequency difference squared (i.e.${\sim}$4 in the case of the 2-1 to 1-0 line ratios) for increasing excitation temperature\footnote{Under LTE, we assume $T_{\rm obs}\approx\phi_{\rm bf}(1-e^{-\tau})\left(J_\nu(T_{\rm ex})-J_\nu(T_{\rm bg})\right)$, where $J_\nu$ refers to the Planck function \citep{Wilson2009}, {$\phi_{\rm bf}$ specifies the beam filling factor,} and $T_{\rm ex}$ indicates the excitation and $T_{\rm bg}$ the background CMB temperature (2.7\,K). If $\tau{\gg}1$, then taking the ratio $T_{\rm obs}^{2-1}/T_{\rm obs}^{1-0}$ will tend to unity when $k_{\rm B}T_{\rm ex}{\gg} h\nu$ and $T_{\rm ex}{\gg}T_{\rm bg}$. For the optically thin case, the opacity term remains relevant, and the ratio in the high-temperature limit ($k_{\rm B}T_{\rm ex}{\gg} h\nu$) tends to a value of 4 for the 2-1 to 1-0 transitions.}. {The measured ratios of $\sim$1.4--2.1 are lower than would be expected for high excitation, in the optically thin regime. Under such optically thin LTE assumptions, would correspond to moderate excitation temperatures of order 10--20\,K rather than uniquely indicating highly excited gas. More generally, however, the excitation ratios depend on temperature, density, optical depth, and beam filling factor, and similar ratios can therefore arise from different combinations of these physical conditions.}  So far, GMC-scale resolved observations of the (2-1)/(1-0) line ratio for these isotopologs remain rare. Contrasting to comparable environments, we note that in luminous infrared galaxies, previous observations measure a similar degree of enhanced line ratios in their centers \citep[e.g.,][]{Sliwa2017}. Therefore, the {$^{13}$CO and C$^{18}$O low-$J$ excitation } ratios above unity {indicate substantial excitation of the $J=2$ level and can be produced by higher temperatures and/or densities, but do not by themselves uniquely constrain the gas temperature, density, or optical depth. Indeed, using the same SMA and NOEMA CO isotopolog line observations, \citet{Zhang2025} report temperatures ${>}20$\,K and H$_2$ volume densities $\gtrsim10^{4}$\, cm$^{-3}$, based on non-LTE single-zone line modeling with \texttt{RADEX}.}

\subsubsection{CO isotopolog ratios}
Contrasting different CO isotopolog line species provides constraints on a different number of key aspects of the molecular gas conditions, such as the line emission opacity (if comparing an optically thin to an optically thick line) {or} the CO isotopolog species abundance ratios. In particular when contrasting two optically thin emission lines, their ratio {probe} changes in the underlying {relative} molecular abundance ratio. 
Comparing the 1-0 to the 2-1 ratio of the different species (i.e., $R_{10}^{13/12}$ to $R_{21}^{13/12}$), we find that the 2-1 line ratios are consistently higher by a factor of ${\sim}1.75$ on average. This is most likely related to opacity effects and differences between the 1-0 and 2-1 transition emission for the species, with the 2-1 transition being more optically thin.

\begin{figure*}
    \centering
    \includegraphics[width=\textwidth]{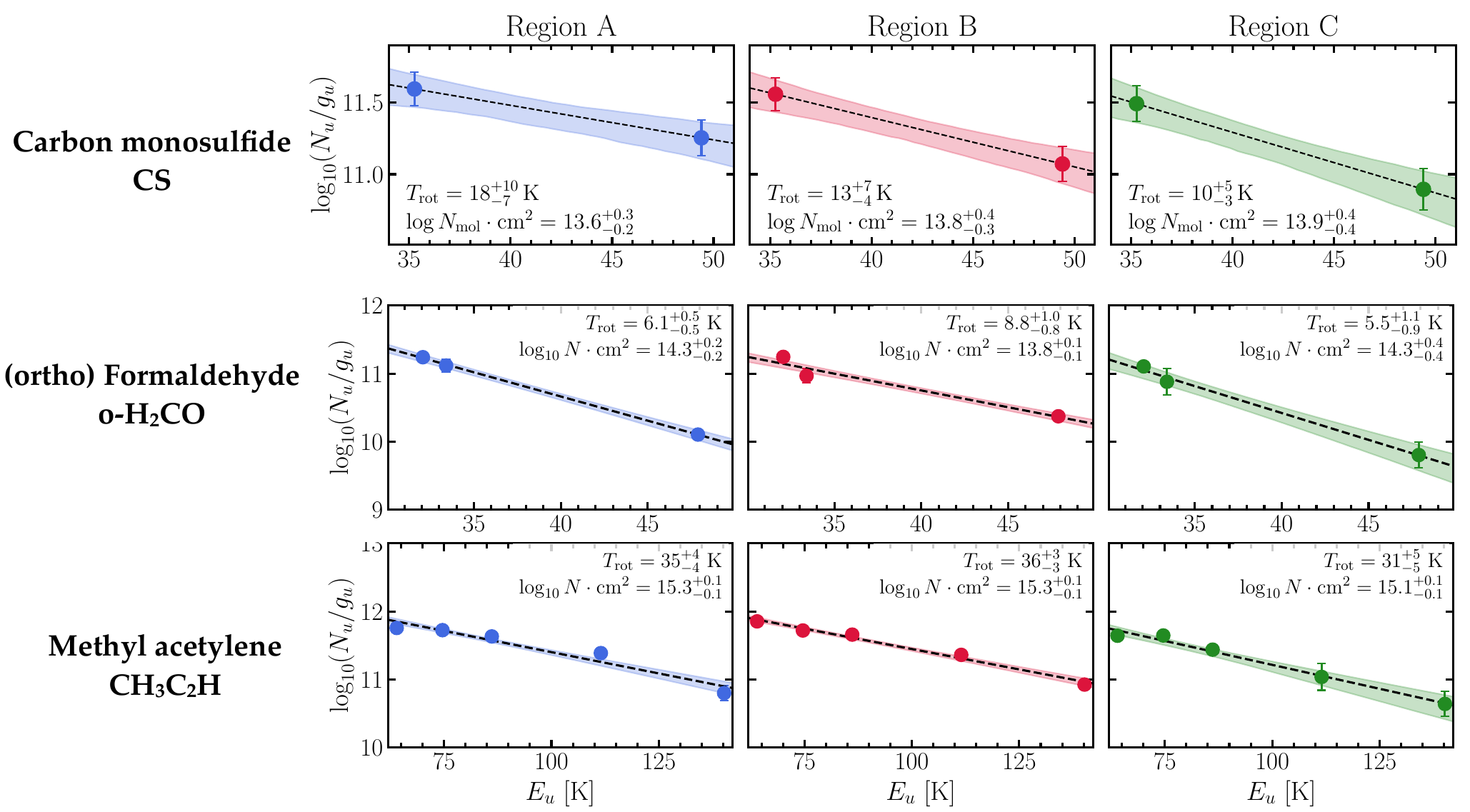}
    \caption{\textbf{Overview of the rotational diagram}. For three emitters, we detect multiple transitions with a sufficient difference in energy such that we can perform a rotational diagram to derive an estimate for the rotational temperature and total column density. The panels show the resulting rotational diagram for the emission extracted from the three knots. The black dashed lines shows the linear regression fit through the points, while the shaded regions shows the 1$\sigma$ uncertainty to the fit. The derived rotational temperature and total molecular column density is indicated in the top right of each panel.   }
    \label{fig:rot_diag_final}
\end{figure*}

For the $^{13}$CO-to-$^{12}$CO ratio, we measure an average value of 0.06 for $R_{10}^{13/12}$ and, with 0.10, a slightly higher ratio for $R_{21}^{13/12}$. The value for knot B is consistently lower at 
0.05 and 0.09 than compared to knot A and C, respectively.
Comparing the ratios to measurements from a sample of other nearby galaxy centers, we find that the ratio of the $^{13}$CO-to-$^{12}$CO ratios of ${\sim}$0.06--0.1 (for the 1-0 and 2-1 transitions) are systematically lower in M82. For instance, the central ratios in M\,51 are higher by a factor of 2--3 \citep[e.g., $R_{10}^{13/12}{=}0.15$;][]{denBrok2022}. Similarly, \citet{Israel2020} reported that the majority of nearby galaxy centers show $R_{10}^{13/12}$ around 0.1. We note, however, that at kiloparsec-scale, \citet{Cormier2018} report lower values around 0.05 for some galaxy centers (e.g., NGC3627 or NGC0628) while ALMA VERTICO observations of a sample of nearby galaxies show more constant ratio values around 0.1 \citep{Davis2025}.  Conversely, at similar physical resolution to the M82 SMA observations. \citet{Teng2023} report line ratio values in the nuclear region of NGC\,3627 that are consistent with our measurements. 

The $R_{10}^{18/12}$ and $R_{21}^{18/12}$ show a similar behavior as the $^{13}$CO-to-$^{12}$CO ratio across the three knots, with systematically higher values measured in knot B. The overall average of 0.01 for the 1-0 transition ratio is lower with respect to findings reported in nearby galaxy centers. The value in M\,51, that hosts an active galactic nucleus, is higher by a factor of 2--3 \citep{denBrok2022}. We note that values similar to that M82 are reported in ULIRGs, however \citep[e.g., values ranging from 0.012--0.025 for $R_{10}^{18/12}$; ][]{Brown2019}. 
In line with this, we also find elevated C$^{18}$O-to-$^{13}$CO line ratios with respect to nearby galaxy disks. {However,} matching the values reported for NGC253 \citep{Martin2019} and spiral galaxy centers \citep[e.g., NGC\,4321 and NGC\,6946;][]{JDonaire2017}, although not as high as reported in ULIRGs, where {, as a possible explanation,} such high ratios {have been interpreted to be related to a} top-heavy initial mass function \citep{Brown2019} {connected to selective nucleosynthesis enhancing the abundance of $^{12}$C and  $^{18}${O} with regard to  $^{13}$C \citep{Romano2017, Zhang2018}}. Nonetheless, the ratios we measure in M82 {are consistent with an} increased C$^{18}$O abundance ratio with respect to $^{12}$CO and $^{13}$CO, as is evident by the high $R_{10}^{18/13}$ and $R_{10}^{18/12}$ ratios. Likely, either lower $^{13}$CO abundances and/or a decrease in  $^{12}$CO opacity can also explain the lower $R_{10}^{13/12}$ ratio. We note that non-LTE molecular line modeling can provide {actual quantitative} constraints on the opacity and abundance ratios \citep[see][]{Zhang2025}

In summary, we find for all isotopolog line intensity ratios a consistent pattern for the three knots, where in particular knot B stands apart with lower $^{13}$CO-to-$^{12}$CO and C$^{18}$O-to-$^{12}$CO ratios. Since these ratios trace primarily changes in opacity, this {agrees with} lower $^{12}$CO optical depths in the nuclear region, most likely dynamically driven {by, for example, turbulence or inflowing gas leading to larger line widths  \citep{Papadopoulos2012,Teng2023}}. In turn C$^{18}$O-to-$^{13}$CO, which primarily traces isotopolog abundances, is flat across the three knots, indicating a similar degree of mixing of the species. 

\paragraph{Ratios involving $\rm C{^{17} O}$(2-1)}
We comment here separately, as resolved measurements of C$^{17}$O (and the detection of this species in general) are rare. Contrasted with M\,51, the ratios we find with the intensity of C$^{17}$O {in the denominator} are significantly lower\footnote{We note, however, that \citet{denBrok2022} report the ratios for the 1-0 instead of the 2-1 transition.} by  a factor of ${\sim}$5. Detection of the C$^{17}$O isotopolog has also been reported in the starburst galaxy NGC253 \citep{Henkel2014, Martin2021}, finding lower C$^{17}$O/C$^{18}$O line intensity ratios and linking such values to the impact of vigorous massive star formation in a nuclear starburst.

\subsection{Other detected {atomic} and molecular species}
\label{sec:otherLine}
\begin{figure*}
    \centering
    \includegraphics[width=\textwidth]{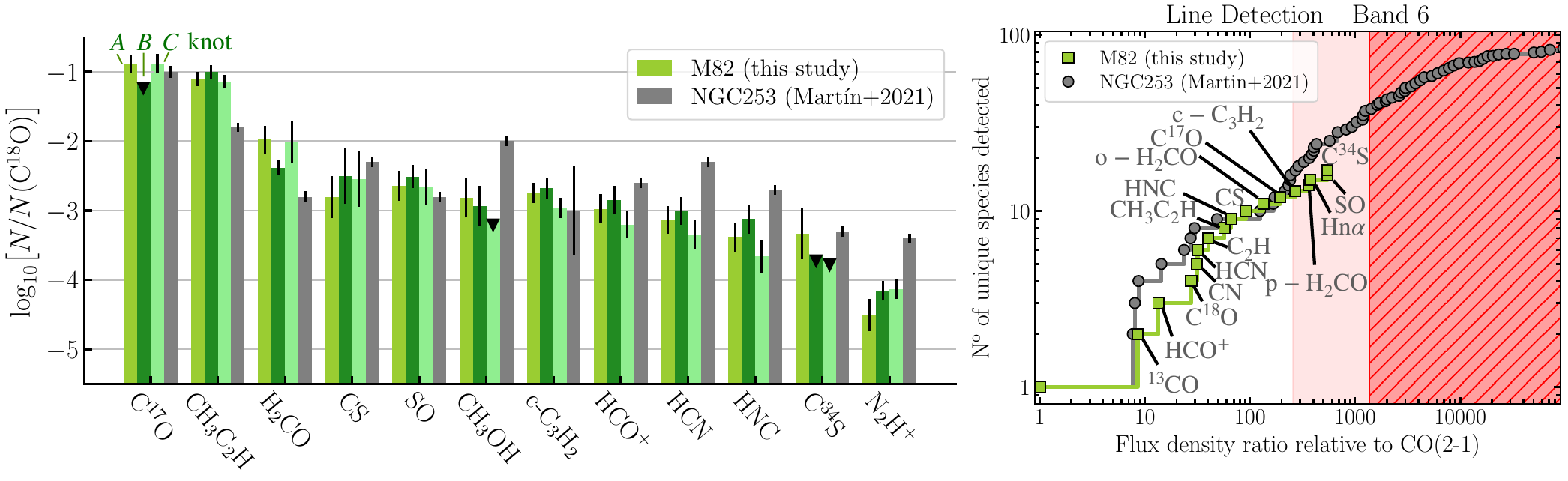}
    \caption{\textbf{ Beam-averaged column-density ratios and Band 6 molecular ranked line-brightness distribution.} {\textit{Left}: Comparison of the fractional abundances (in terms of beam-averaged column-density ratios) between M82 (green; three knots separately) and NGC253 \citep[gray; ][]{Martin2021} for different molecules with respect to C$^{18}$O. The abundances for M82 of species for which we did not perform the rotational level analysis have been calculated assuming a rotational temperature of $T_{\rm rot}{=}20{\pm}10\,\rm K$. In case of a non-detection for a species in a knot, the abundance fraction indicates the 2$\sigma$ upper limit (indicated by the downward triangle). We note that the abundance ratios for NGC253 have been derived from an LTE fit to the observed spectra and do not assume a constant rotational temperature. \textit{Right}}:  Number of molecular species detected as function of the line brightness of $^{12}$CO(2-1) relative to the line intensity {(in units Jy/beam)} within Band 6 {(i.e., 211--275 GHz)}. The green points mark the detection number for M82. We label the species that pass each detection threshold for M82. We stress that this does not correspond to the particular detected species in NGC253, which differ. Given the variable noise within the 199--314 GHz range, the hatched region shows where no 3$\sigma$ detection is possible across the range. The lighter shaded red region shows the range in which only parts of the spectral coverage reach the sensitivity required to detect spectral lines at that ratio with respect to $^{12}$CO(2-1). Therefore, within the light red region, our measurements constitute a conservative lower limit for the detection number. For reference, the gray points show the Band 6 detection number for NGC253 \citep{Martin2021}. }
    \label{fig:detect}
\end{figure*}

In addition to CO isotopologs, we detected {hydrogen radio recombination lines and} emission from numerous other molecules in the 199--314\,GHz frequency range. The detected species include up to 7-atom molecules. We provide an overview of the particular species and the corresponding transitions for which we obtain significantly detected resolved emission in \autoref{tab:line_summary} and highlight the spectral coverage for a reference sightline in M82 in Fig. \ref{fig:spec_analysis}. Furthermore, we provide the moment-0 intensity of selected emission lines in Fig. \ref{fig:line_overview} (for reference, each panel also shows the spectrum within the highlighted aperture covering the North-Eastern knot). We discuss the different detected species separately, sorted by the number of atoms. If more than two transitions with sufficient upper-level energy difference ($\Delta E/k_B{>}5$\,K) are available for a given molecular species, we perform a rotational level analysis to constrain the column density and rotational temperature on a sightline-by-sightline basis. The resulting rotational temperature and total column density derived is shown in Fig. \ref{fig:rot_diag_final}. {For general reference the left panel in Fig. \ref{fig:detect} presents the beam-averaged column-density ratios of the main species detected in knots A, B, and C, using the line intensities listed in \autoref{tab:line_atlas}, calculated assuming a rotational temperature of 20\,K if the column density is not derived from the rotational level analysis. The derived numerical values are provided in \autoref{tab:columndensity_estime}.} We discuss the details of the rotational level analysis in Appendix \ref{app:rotdiag}. {We note, as outlined in Appendix \ref{app:rotdiag}, that since we assume the line emission to be optically thin, the column densities should be interpreted as lower limits. Therefore, we rather focus on the relative change of the abundances between the three knots for the individual knots rather than the absolute abundance, or column density values.}

\paragraph{Hydrogen recombination lines}
The spectral frequency coverage includes four hydrogen recombination lines. These lines are also associated with proto-super stellar clusters in other starbursts \citep[e.g.,][]{Emig2020,Mills2021}. {Under the assumption of local thermodynamic equilibrium, these lines can be used to estimate the electron temperature of the ionized gas \citep[e.g.,][]{Churchwell1975}. However, the hydrogen recombination lines can also be strongly amplified due to the inverted level populations, leading to maser lines \citep{Baez-Rubio2018,Zhu2022,Lu2025} and breaking the LTE assumption used to estimate the electron temperature}.
We detect three of these lines, H$31\alpha$, H$30\alpha$, and H$28\alpha$, across at least one sightline, while H$29\alpha$ at 256.302\,GHz is blended with the brighter CH$_3$C$_2$H line. The H$31\alpha$ and H$30\alpha$ are detected across the three knots each at ${>}3\,\sigma$. The brightest emission originates from knot B (central nucleus) with integrated brightness temperature of $(7.1{\pm0.9})\,\rm K\,km\,s^{-1}$ for H$31\alpha$  and $(6.1{\pm0.8})\,\rm K\,km\,s^{-1}$ for H$30\alpha$. The reason for the enhanced emission from knot B is likely the larger number of young super stellar clusters that are found within 100\,pc from the center of M82 \citep{Barker2008}.
The H$28\alpha$ line is only detected when stacking across the three knots.

\paragraph{Carbon monosulfide -- CS} Emission from carbon monosulfide (CS) and its isotopologs is regularly detected and reported in extragalactic sources, especially in starburst galaxies \citep[e.g.,][]{Henkel1985,Baan1990,Bayet2008,Chidiac2020,Krieger2020,Martin2021,Levy2021,Bouvier2024,Humire2025}. {With the 5--4 and 6--5 rotational transitions (which are covered by the SMA observations we present) having an effective excitation density} of ${\sim}10^5\,\rm cm^{-3}$ {at 50\,K} \citep{Shirley2015}, they trace the distribution of dense molecular gas. Subsequent CS formation, destruction, and fractionation pathways are discussed in detail in \citet{PineaudesForets1986}, \citet{Drdla1989}, and \citet{Humire2020}; a simple steady-state gas chemistry can generally explain observed abundances in the ISM. Our observations cover the CS(5-4) transition at ${\sim}$245\,GHz (see center right panel in Fig. \ref{fig:line_overview}) and the CS(6-5) transition at ${\sim}294$\,GHz. In particular knot A shows higher CS(6-5) emission (with an integrated brightness temperature of ${\sim}17\,\rm K\,km\,s^{-1}$) compared to knot B and C, while the CS(5-4) emission is more constant across the three knots. 

Implementing the rotational level analysis, the top left panel of Fig. \ref{fig:rot_diag_final} shows the variation of the CS rotational temperature and column density across the central region of M82. With {$18^{+10}_{-7}$\,K,} the temperature is higher in knot A than the rest of the center, while the column density is slightly lower at {$\log_{10}(N_{\rm CS}/\rm cm^{-2})=13.6$} (see \autoref{tab:abundance_results}). This therefore {is consistent with} enhanced excitation {from} stronger UV radiation and/or elevated cosmic-ray ionization.

\paragraph{Cyano radical -- CN}
Emission from cyano radical (CN) is a tracer of PDRs, forming through the photodissociation of HCN, and has been extensively studied in various extragalactic environments, particularly in starburst and active galactic nuclei \citep[e.g.,][]{Henkel1988, Aalto2002,Fuente2005,Wilson2018, Martin2021, Ledger2021,Harada2024,Ledger2025}. 
Enhanced CN emission relative to HCN is commonly associated with PDR-dominated environments. We note that chemical models also predict increased CN abundances in the presence of higher X-ray ionization rates, such as in the vicinity of an active galactic nucleus \citep[][]{Krolik1983,Lepp1996}. With our observations, we cover three CN transitions that we detect significantly across the central molecular disk of M82 (see center left panel in Fig. \ref{fig:line_overview}).
The CN emission generally is strongest in knot B (the nuclear region). The CN(5/2-3/2) emission, for instance, reaches an integrated brightness temperature of ${\sim}90\,\rm K\,km\,s^{-1}$. {The relative strength of CN emission is consistent with strong FUV field in the central region, but it could also be a result of dissociation by X-ray/cosmic rays  as shown in \citet{Fuente2008}.}

\paragraph{The workhorse dense-gas tracers: Hydrogen cyanide, formyl cation, and hydrogen isocyanide}
Emission from hydrogen cyanide (HCN) and hydrogen isocyanide (HNC), along with the emission of the formyl cation (HCO$^+$) is becoming increasingly a tracer of the high-density molecular ISM in extragalactic surveys \citep[e.g.][]{JDonaire2019, Beslic2021, GarciaRodriguez2023,Neumann2023, Stuber2025b,Neumann2024} and starburst environments \citep[e.g.,][]{Kepley2014,Krieger2020,Bolatto2021,Harada2021,Levy2021,Martin2021,Mills2021,Behrens2024,Li2024}.  The HCN and HCO$^+$ transitions have higher critical densities compared to the low-$J$ CO lines \citep{Shirley2015}. We cover the 3--2 rotational transition at ${\sim}$265--270\,GHz with our SMA observations (see second to last row in Fig. \ref{fig:line_overview}). The HCN and HCO$^+$ show similar levels of emission across the three knots. In contrast, the HNC(3-2) line is twice as bright in knot B as compared to knot A and C, { with the intensity ratio HCN/HNC(3-2)=$0.8{\pm}0.3$ in region B (while region A has a ratio of $2.0{\pm}0.8$ and region C has 1.5${\pm}0.4$}. 

\paragraph{Diazenylium -- N$_2$H$^{+}$} 
Resolved giant molecular cloud studies in the Milky Way suggest that emission of diazenylium preferentially traces the distribution of the dense molecular gas associated with star formation over HCN or HCO$^+$ \citep[e.g.,][]{Pety2017, Barnes2020}. An explanation for the advantages that makes N$_2$H$^+$ a more reliable tracer of dense gas is that in low-density regimes, we expect N$_2$H$^+$ to be destroyed. In contrast, Diazenylium (N$_2$H$^+$) remains in the interior of dense clumps of clouds, where CO is chemically depleted or more efficiently shielded \citep[][]{Bergin2007}. \citet{Eibensteiner2022} and \citet{JimenezDonaire2023} also reported N$_2$H$^+$ in the active star-forming  center of NGC\,6946. They argued that the N$_2$H$^+$ emission originates from unresolved highly shielded regions similar to the dark clouds in the MW. 
A remaining challenge for its use as dense gas tracer is that emission from N$_2$H$^+$ is usually fainter by an order of magnitude than that from HCN or HCO$^{+}$, however, making its detection challenging and observationally expensive in the context of extragalactic sources. Hence, its detection so far is limited to a small number of extragalactic sources \citep[e.g., ][]{Meier2005,Harada2019,Martin2021, denBrok2022,JimenezDonaire2023,Stuber2023,Bao2024}. We cover the 3--2 transition at 279.5\,GHz within our observed frequency window. As is evident from the bottom left panel of Fig. \ref{fig:line_overview}, we detect this transition across the center of M82 but it is significantly fainter than the HCN and HCO$^{+}$ transitions (by a factor of 5--10).

\paragraph{Formaldehyde -- H$_2$CO}
The Formaldehyde (H$_2$CO) molecule is thought to form on the surfaces of icy dust grains via the hydrogenation of CO \citep[e.g., ][]{Charnley1997,Watanabe2002}. After its formation, H$_2$CO is expected to be released into the gas phase by shocks or UV heating. Based on its formation mechanism, it is expected to trace the denser molecular gas \citep[][]{Bayet2008}. Formaldehyde is a viable rotational temperature tracer as multiple transitions are regularly observable \citep{Mangum1993ApJS,Mangum2019,Martin2021}. In our observations, we cover and detect seven different transitions (see \autoref{tab:line_summary}; {including three para-, and four ortho-transitions}) of varying signal-to-noise (see Fig. \ref{fig:line_overview}). The (ortho) H$_2$CO($3_{1,3}$--$2_{1,2}$) line is detected in all three knots at similar integrated brightness temperatures (${\sim}$10\,K\,km\,s$^{-1}$). All other Formaldehyde transitions are detected at lower signal-to-noise. We note that the higher excitation H$_2$CO(4$_{1,4}$-3$_{1,3}$) transition shows higher intensities in knot A as opposed to knot B \& C, potentially indicating enhanced excitation and/or differences in the local radiation field. However, using the rotational diagram {using only the ortho H$_2$CO lines}, we find no significant variation of the temperature and column density across the three knots within M82's central region. 

\paragraph{Cyclopropenylidene -- c-C$_3$H$_2$}
The cyclopropenylidene (c-C$_3$H$_2$) molecule consists of five atoms and is formed as a result of gas phase ion-molecule reactions with cyclopropenyl cations \citep{Thaddeus1985,Adams1987}. 
{While this molecule is common in the ISM, observations in the Milky Way have found it to be similarly abundant also in PDRs \citep{Teyssier2004,Pilleri2013,Guzman2015}} 
Its detection is reported in the NGC253 starburst \citep{Martin2021}. We detect three different transitions significantly resolved across M82's central region at ${\sim}216$, ${\sim}218$ GHz, and ${\sim}251$ GHz (see Fig. \ref{fig:line_overview}). All three knots show a similar strength of cyclopropenylidene emission. {Since the line at ${\sim}251$\,GHz is only available at coarser angular resolution, we do not provide a rotational level analysis for this species.}

\paragraph{Methanol -- CH$_3$OH} The methanol (CH$_3$OH) molecule, first detected in the space toward the Sagittarius complex by \citet{Ball1970} and later in the extragalactic object NGC253 by \citet{Henkel1987}, is composed of a methyl group (CH$_3$) bonded to a hydroxyl group (OH). 
Methanol is well known for readily undergoing population inversion under specific interstellar conditions, giving rise to strong maser emission. Over a thousand methanol masers have been detected within the Milky Way \citep[e.g.,][]{Yang2019}, and several masing transitions have been observed even beyond the Local Group \citep{Gorski2018,Humire2022}.
Within our observed frequency range we detected the $3_1$--$3_0$ transition of methanol at 305.474 GHz (Table~\ref{tab:line_summary}).

\paragraph{Methyl acetylene -- CH$_3$C$_2$H}
The detection of methyl acetylene (CH$_3$C$_2$H) dates back to the 1990s with IRAM 30m telescope observations of the central region \citep{Mauersberger1991}. With seven atoms, methyl acetylene constitutes the most complex (in terms of size) molecule we detect across the center of M82. We detect significant resolved emission at ${\sim}205$\,GHz, ${\sim}222$\,GHz, ${\sim}239$\,GHz, ${\sim}256$\,GHz {(but only observed at 8.4$''$, so we do not include this line in the further analysis)}, ${\sim}273$\,GHz, ${\sim}290$\,GHz, and ${\sim}307$ GHz with its integrated brightness temperature of ${>}30\rm\,K\,km\,s^{-1}$ (for the 12--11 and 13--12 transitions) being one of the brightest among the other molecular lines covered in our sample in addition to the CO isotopologs.
The three knots show roughly the same emission strength for all transitions.
With six different lines within our spectral coverage, we can also perform the rotational diagram for methyl acetylene. In contrast to the other lines we used to derive a rotational diagram, CH$_3$C$_2$H is a symmetric top rotor, and its emission line consists of unresolved $K$ components for a given $J$ transition. Therefore, we treat the line as a blended line to derive the corresponding intensity of the $K=0$ transition ({following the methodology outlined by \citealt{Martin2006_ngc253}}; see Appendix \ref{app:rotdiag} for details). We find significantly higher rotational temperatures ($>30\,$K), matching measurements by \citet{Aladro2011a}. 
The relatively high {column densities} {(${>}10^{15}$cm$^{-2}$)} are, on first glance, counter-intuitive in the presence of PDRs as the molecule is expected to be destroyed in the presence of strong UV radiation. \citet{Aladro2011a} propose as an explanation that the destruction by UV is balanced by  ion
molecule reactions that result in the additional formation of methyl acetylene, thereby still enhancing its abundance.

%%%%%%%%%%%%%%%%%%%%%%%%%%%%%%%%%%%%%%%%%%%%%%%%%%%%%%%%%%%%%%%%%%%%%
%
%.     Discussion 
%
%%%%%%%%%%%%%%%%%%%%%%%%%%%%%%%%%%%%%%%%%%%%%%%%%%%%%%%%%%%%%%%%%%%%%

{\renewcommand{\arraystretch}{1.4}
\begin{table}
    \caption{Distribution of molecular rotational temperature and {column densities}.  }\label{tab:abundance_results}
    \centering
    \begin{tabular}{lccc}
    \hline \hline 
    Molecule&Region&$N_{\rm mol}$&$T_{\rm rot}$\\
    & &[log$_{10}$(N/cm$^{-2}$)] & [K]\\\hline
    \multirow{3}{*}{CS}  & A & $13.6^{+0.3}_{-0.2}$ & $18^{+10}_{-7}$ \\
    & B & $13.8^{+0.4}_{-0.3}$ & $13^{+7}_{-4}$  \\
    & C & $13.9^{+0.4}_{-0.4}$ & $10^{+5}_{-3}$ \\\hline
    \multirow{3}{*}{o-H$_2$CO} &A& $14.3^{+0.2}_{-0.2}$ &$6.1^{+0.5}_{-0.5}$ \\
    & B  &$13.8^{+0.1}_{-0.1}$ & $8.8^{+1}_{-0.8}$  \\
    & C &$14.3^{+0.4}_{-0.4}$ & $5.5^{+1.1}_{-0.9}$ \\\hline
    \multirow{3}{*}{CH$_3$C$_2$H} &A & $15.3^{+0.1}_{-0.1}$ &$35^{+4}_{-4}$ \\ 
     & B & $15.3^{+0.1}_{-0.1}$ &$36^{+3}_{-3}$ \\
    & C & $15.1^{+0.1}_{-0.1}$&$31^{+5}_{-5}$ \\\hline\hline
\end{tabular}
\end{table}
}

\paragraph{Reflection of molecular line emission across the three knots} 
Across the molecular inventory presented here, the three knots show similarities and clear chemical (emission) differences. Knot B, coincident with the nuclear region, exhibits enhanced hydrogen recombination line emission and stronger CN and HNC emission, consistent with a higher concentration of young massive stellar clusters and an intenser radiation field (consistent with the finding from \citealt{Barker2008}). In contrast, knot A shows systematically enhanced emission or abundances in several dense-gas tracers, including CS, H$_2$CO, c-C$_3$H$_2$, and CH$_3$C$_2$H, suggesting elevated excitation and a chemically evolved molecular environment potentially shaped by strong UV radiation. Knot C generally shows line intensities comparable to knots A and B for the brightest dense gas tracers, but lacks similarly strong enhancements in the more chemically sensitive species. Taken together, these results indicate that while the central molecular disk of M82 shares a broadly similar dense-gas reservoir across all three knots, local variations in stellar feedback, radiation field strength, and chemical processing of timescales ${<}6\,${{M}}yr (assuming simple {circular} orbital motion across the central ring {{with $r{\approx}200$\,pc}} that traced by knot A and C) produce measurable differences in the molecular excitation and chemistry.

\section{Discussion } \label{sec:disc}
\subsection{Starburst nature of M82}
Previous studies have highlighted that the molecular line composition of M82 differs from that of other nearby starbursts, most notably NGC253 \citep[e.g.,][]{Martin2003,Martin2009,Aladro2011,Krieger2020}. {The left panel in Fig. \ref{fig:detect} directly compares the fractional abundance (in terms of  beam-averaged column-density ratios) with regard to C$^{18}$O between M82 (all three knots) and NGC253. We note that hence the information is relative, and the comparison depends on the reference species used (see also \citet{Martin2011}, who similarly report the abundance ratios in terms of C$^{18}$O and C$^{34}$S for Arp220 and NGC253). In this regard, M82 shows a (${>}0.5\,$dex) overabundance of CH$_3$C$_2$H and H$_2$CO, and a significant (${>}0.5\,$dex) underabundance of  CH$_3$OH, HCN, and N$_2$H$^{+}$. The overabundance of CH$_3$C$_2$H has previously been reported at coarser scale by \citet{Aladro2011} (who looked at relative abundance in regard to C$^{34}$S) and linked to emission from intermediate density regions. The higher H$_2$CO could be a consequence of photo-evaporation \citep[rather than shocks as in NGC253; ][]{Aladro2011}. Conversely, the underabundance of CH$_3$OH in M82 might be due to a combination of reduced shock-driven grain-mantle injection \citep{Aladro2011} and enhanced photodissociation. The low HCN abundance might be linked to the fact that the high-J HCN has been reported to be significantly subthermally excited \citep{Wang2025}, thus using the HCN(3-2) line might lead to underestimating the total HCN column density. Finally, the N$_2$H$^{+}$ underabundance could be linked to a combination of reduced N$_2$ availability in UV-exposed gas, enhanced electron recombination, and a smaller fraction of well-shielded molecular material. }In general, our SMA observations, {detecting multiple typical PDR tracers including HCO$^+$, c-C$_3$H$_2$, CH$_3$C$_2$H, and CN, are in agreement with} these earlier findings and further {support} the interpretation that a large fraction of the molecular ISM in M82 is shaped by intense stellar feedback and strong UV radiation. At the same time, our spatially resolved observations reveal that this feedback-driven chemistry is not uniform across the CMZ. While the nuclear knot (B) shows enhanced recombination line and CN emission, consistent with a stronger local radiation field and ongoing massive star formation, knot A exhibits enhanced abundances of several chemical species, indicating localized differences in excitation and chemical processing on scales of ${\sim}70$\,pc. Taken together, the molecular inventory and its spatial variations {are consistent with the commonly proposed evolutionary scenario in which M82 represents a later feedback-dominated stage of starburst evolution \citep{GarciaBurillo2002, Martin2006_ngc253, Aladro2011}. }
{The molecular inventory of M82 is consistent with chemistry affected by widespread PDR conditions. In contrast, the central region of NGC253 exhibits a rich molecular inventory, but the differing sensitivities of the two datasets limit us from determining whether M82's molecular gas intrinsically contains fewer molecular species or different molecular abundances apart from the species shown in Fig. \ref{fig:detect}.}

\subsection{Comparing the ranked line-brightness distribution}
Using ALMA observations of NGC253, \citet{Martin2021} constructed a molecular line {brightness distribution for the starburst NGC253}. Their Fig.~10 presents the number of detected species as a function of the flux of the brightest line within each ALMA frequency band. In {the right panel of} Fig. \ref{fig:detect}, we reproduce this analysis using our SMA wide-band observations, focusing specifically on the ALMA Band~6 frequency range (211–275\,GHz) to match their Fig.~10. Given that our observations are approximately two orders of magnitude less sensitive, the number of detected species is -- as expected -- lower: we identify 19 species (including hydrogen via the H{{n}}$\alpha$ line) in M82 across this frequency range, compared to the ${\sim}100$ species reported by \citet{Martin2021} for NGC253.

Despite this difference in sensitivity, the overall shape of the {ranked line-brightness distribution}  in M82 resembles that of NGC253. Only the first five species require a higher flux ratio relative to $^{12}$CO(2--1) in order to be detected in M82, whereas beyond the top eight lines the {ranked line-brightness distributions} converge and appear nearly identical for flux ratios in the range 60--200. We note that these first five tracers include CN and HCN, which can also be sensitive to the UV field. Deviations then emerge again at high flux ratios (${\gtrsim}200$), where our M82 measurements are limited by variable noise across the covered frequency range and so some line detections are likely constrained to upper limits. Some of these deviations, however, might also be linked to the different chemistry (i.e., PDR-dominated and shock-dominated in regions), but this cannot be confirmed by our data.

The close agreement up to flux ratios of ${\sim}200$ between the ranked line-brightness distributions of M82 and NGC253 suggests that such a line-brightness distribution, {in terms of number of detectable species for a given sensitivity,} may be broadly representative for starburst environments, despite potential differences in star formation history, excitation conditions, or chemical enrichment. However, systematic surveys across a larger set of nearby starbursts and (U)LIRGs are still required to establish how universal these {line-brightness distribution metrics} are, and to determine whether the similarities we find reflect common underlying ISM properties or are coincidental. Deep wide-band line surveys with ALMA and SMA would provide the statistical basis to distinguish between galaxy-to-galaxy variations and genuinely universal starburst line templates.

%%%%%%%%%%%%%%%%%%%%%%%%%%%%%%%%%%%%%%%%%%%%%%%%%%%%%%%%%%%%%%%%%%%%%
%
%.     Conclusion
%
%%%%%%%%%%%%%%%%%%%%%%%%%%%%%%%%%%%%%%%%%%%%%%%%%%%%%%%%%%%%%%%%%%%%%
\section{Conclusion} \label{sec:conc}

We presented SMA wide-band observations of the central region of M82 covering the frequency range from 199--314\,GHz at an angular resolution of 70\,pc. Our results are listed below.

\begin{itemize}
    \item The SMA observations include the significant detection of the 2--1 transitions of $^{12}$CO, $^{13}$CO, and C$^{18}$O across the central molecular region of M82. The measured isotopolog ratios are consistent with previous evidence of an enhanced relative abundance of $^{12}$CO and C$^{18}$O with respect to $^{13}$CO, likely reflecting the chemically enriched ISM in this actively star-forming environment.

    \item Across the 199--314\,GHz range, we significantly detected 41 emission lines from a wide range of molecular and atomic species. The detected molecular inventory is dominated by species commonly associated with PDR chemistry, consistent with the strong stellar feedback and evolved starburst conditions in M82.

    \item A rotational level analysis performed on a sightline-by-sightline basis revealed significant spatial variations in the excitation and relative abundances of the dense molecular gas throughout the central region. The three main molecular knots share a broadly similar dense gas reservoir, but show clear chemical differentiation on scales of ${\sim}70$\,pc.

    \item The central knot B shows enhanced hydrogen recombination line emission together with brighter CN and HNC emission. This is consistent with a stronger local radiation field and a higher concentration of young stellar clusters. In contrast, the northern knot A exhibits enhanced excitation and/or abundances in several {molecular} species, including CS, H$_2$CO, c-C$_3$H$_2$, and CH$_3$C$_2$H, suggesting a chemically evolved molecular environment shaped by local stellar feedback and gas-phase chemistry.

    \item {We compared the fractional abundance ratios (in terms of beam-averaged column density ratios over C$^{18}$O) we found for M82 with those reported for NGC253. We found higher ratios in M82 across the three knots for CH$_3$C$_2$H and H$_2$CO and lower ratios for CH$_3$OH, HCN, and N$_2$H$^{+}$ than reported in NGC253.}

    \item In comparison to the Band 6 molecular line inventory of NGC253, M82 shows a remarkably similar {ranked line-brightness distribution} for transitions with ratios ${>}30$ with regard to the $^{12}$CO(2--1) brightness temperature {despite the different molecular species that contribute to the two inventories}. Although the sensitivity of the SMA data limits a comparison at fainter line levels, {the observed similarity suggests that the relative distribution of molecular line brightnesses might be broadly consistent across nearby starburst galaxies.}
\end{itemize}

These SMA observations, {which we release with this publication,} provide an important step toward constructing a resolved molecular line-brightness distribution for M82. The similarity {in terms of the number of detected species for a given brightness} with NGC253 suggests that such {ranked line-brightness distributions} can capture common characteristics of starburst environments, while the spatial variations observed within M82 demonstrate that local feedback processes can still drive substantial chemical differentiation on cloud-scale environments. Extending this approach to additional nearby starbursts and (U)LIRGs is essential for establishing how universal these spectral patterns are and for connecting the molecular complexity observed in local systems to unresolved starburst galaxies at high redshift.

%%%%%%%%%%%%%%%%%%%%%%%%%%%%%%%%%%%%%%%%%%%%%%%%%%%%%%%%%%%%%%%%%%%%%
%
%.    Rest
%
%%%%%%%%%%%%%%%%%%%%%%%%%%%%%%%%%%%%%%%%%%%%%%%%%%%%%%%%%%%%%%%%%%%%%

\begin{acknowledgements}
The Submillimeter Array is a joint project between the Smithsonian Astrophysical Observatory and the Academia Sinica Institute of Astronomy and Astrophysics and is funded by the Smithsonian Institution and the Academia Sinica. We recognize that Maunakea is a culturally important site for the indigenous Hawaiian people; we are privileged to study the cosmos from its summit.
{We also thank the anonymous reviewer for their insightful and constructive feedback that helped to improve the clarity of the manuscript.}
J.d.B acknowledges support from the Smithsonian Institution as a Submillimeter Array (SMA) Fellow. 
H.A.P acknowledges support from the National Science and Technology Council of Taiwan under grant 113-2112-M-032-014-MY3.
P.K.H. gratefully acknowledges the Fundação de Amparo à Pesquisa do Estado de São Paulo (FAPESP) for the support grant 2023/14272-4.
S.K.S is supported by an International Research Fellowship of the Japan Society for the Promotion of Science (JSPS). 
M.J.J.-D., and M.Q. acknowledge support from the Spanish grant PID2022-138560NB-I00, funded by MCIN/AEI/10.13039/501100011033/FEDER, EU. 
A.S and J.L.V gratefully acknowledge the Collaborative Research Center 1601 (SFB 1601“Habitats of Massive Stars Across Cosmic Time” sub-project A6 and A1) funded by the Deutsche Forschungsgemeinschaft (DFG, German Research Foundation) – 500700252.
\end{acknowledgements}

\bibliographystyle{aa}
\bibliography{references.bib}

\begin{appendix}

\section{Public data release}\label{app:release}
{As part of this publication, we release the SMA observations used in the analysis, together with data products homogenized and convolved to a common angular resolution of $4\farcs2$. The products are published on the Harvard Datavers (doi:10.7910/DVN/BXYQ83). The full release includes the entire 199--314\,GHz spectral range, separated into 2.4\,GHz-wide chunks at the native spectral resolution and prior to continuum subtraction. We also extract the emission lines and provide the continuum-subtracted 3D data cubes together with the corresponding 2D imaging products. \autoref{tab:dataproducts} provides an overview and description of the released data products. }
\begin{table*}[h]
    \caption{Data release products of the M82 SMA wide-band observations.}
    \label{tab:dataproducts}

    \centering
    \begin{tabular}{l l p{9cm}}
    \hline\hline
         Type& Filename & Comment  \\\hline
         Spectral Chunk & \texttt{M82\_imaging\_$\langle\nu_{\rm min}\rangle$\_$\langle\nu_{\rm max}\rangle$\_20kms.fits}& Spectral chunk, 2.4\,GHz wide, at the native spectral resolution; no continuum subtraction applied.\\\hline
         3D Line Cube & \texttt{M82\_$\langle$Line$\rangle$\_$\langle\nu_{\rm rest}\rangle$\_4.2as.fits} & Continuum-subtracted 3D data cube at $4\farcs2$ angular resolution, extracted around an emission line. \\
         $T_{\rm peak}$ & \texttt{M82\_$\langle$Line$\rangle$\_$\langle\nu_{\rm rest}\rangle$\_tpeak.fits} & \multirow{4}{=}{Image products from the PyStructure pipeline. PyStructure processes the data on a hexagonal grid. For these fits file, we have regridded the data back onto a Cartesian grid.}\\
         Channel RMS & \texttt{M82\_$\langle$Line$\rangle$\_$\langle\nu_{\rm rest}\rangle$\_rms.fits} &\\
         Moment-0 & \texttt{M82\_$\langle$Line$\rangle$\_$\langle\nu_{\rm rest}\rangle$\_mom0.fits} &\\
         Error Moment-0& \texttt{M82\_$\langle$Line$\rangle$\_$\langle\nu_{\rm rest}\rangle$\_emom0.fits}& \\\hline
    \end{tabular}
\end{table*}

\section{UV coverage of individual SMA tracks}
\label{app:UVtracks}

\begin{figure*}
    \centering
    \includegraphics[width=0.9\textwidth]{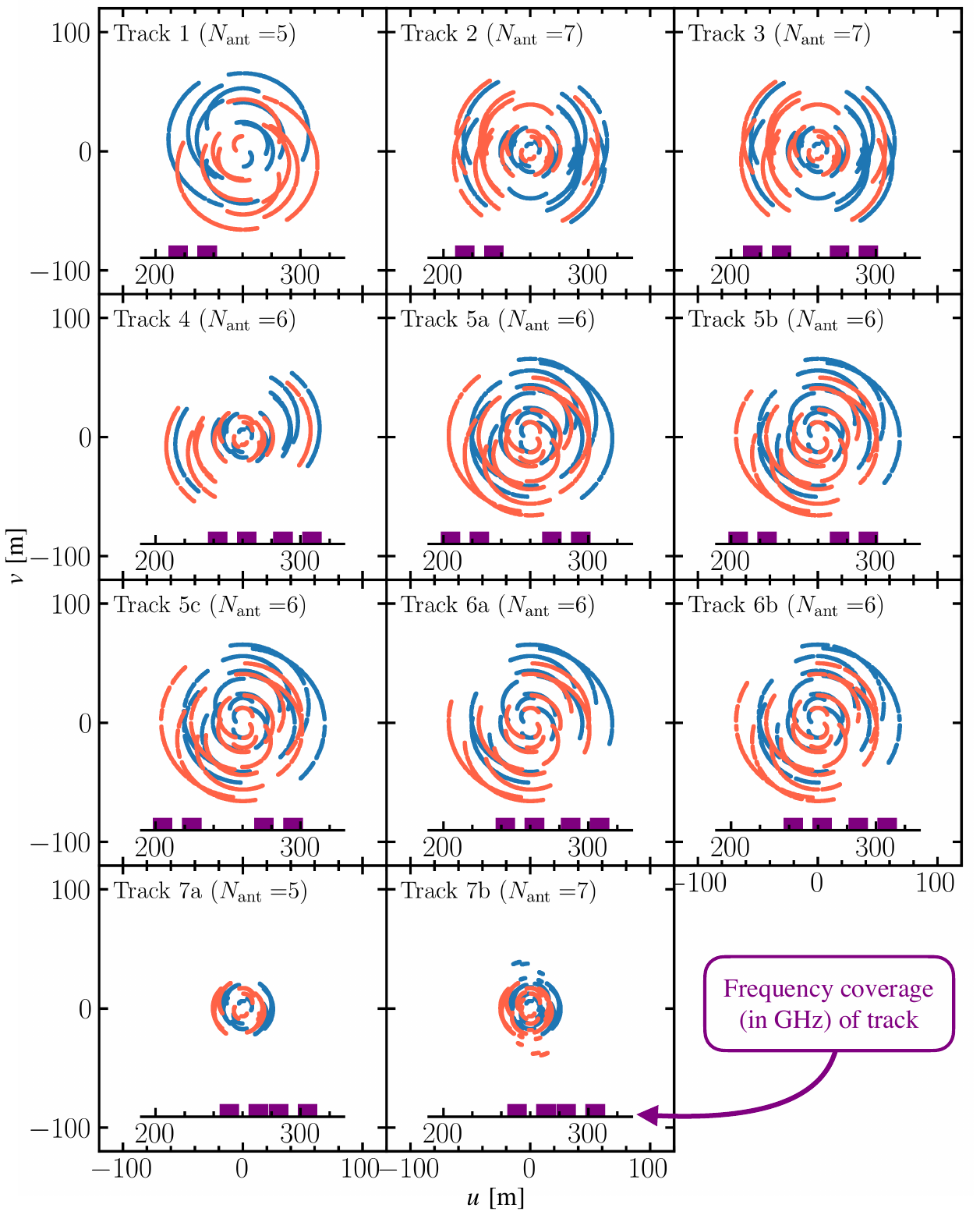}
    \caption{\textbf{UV coverage per track.} Each panel presents the projected baseline lengths ({uv} tracks) per observation. The number of antennas for each track is indicated in the top of the panel. For reference, we include an inset axis that illustrates the spectral coverage (in GHz).  }
    \label{fig:uv_coverage}
\end{figure*}

The complete observations include 11 different tracks (including sub-tracks) covering the 199--314 GHz frequency range. Given the available antennas per track and their positioning within the array, the uv sampling differs. In Fig. \ref{fig:uv_coverage} we present an overview of the uv sampling per track. We note that the uv tracks are presented in terms of the deprojected baseline length (i.e., not accounting for the tuning of the interferometer, which further alters the uv tracks from each other).

\section{Calibrator fluxes}
\label{app:FluxMonitoring}
\begin{figure}
    \centering
    \includegraphics[width=\linewidth]{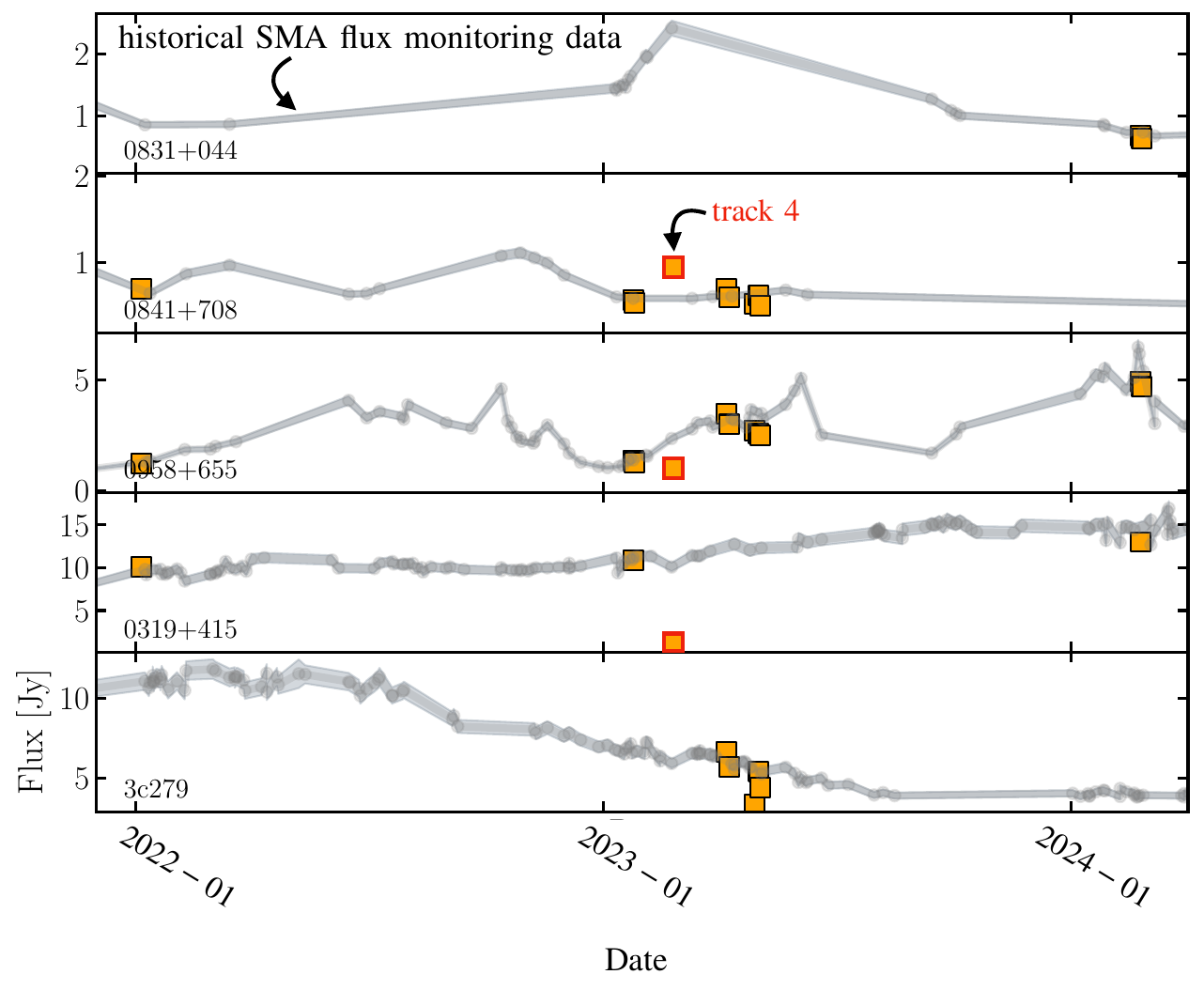}
    \caption{\textbf{Overview of gain and bandpass calibrator fluxes.} Orange markers show the measured fluxes of the gain and/or bandpass calibrators used for the individual tracks. Not all tracks include each of these five calibrators. For reference, historical SMA flux monitoring data are shown in gray. In general, the measured values agree well with the expected range from the monitoring data. Only Track 4 (highlighted in red) consistently shows lower calibrator fluxes; as a result, observations from this track are excluded. }
    \label{fig:flux_monitoring}
\end{figure}

Each track included the observations of gain and bandpass calibrators. Figure \ref{fig:flux_monitoring} presents the measured flux of the calibrators for the various SMA tracks of the M82 wide-band survey. The SMA performs constant monitoring of various calibrator fluxes. For reference, the figure presents the historical flux monitoring data. Track 4 (highlighted in red) shows systematically lower flux values. As a consequence, we have removed the track from the program and do not include it in the data combination for the spectral and continuum imaging.

\section{Flux recovery}
\label{app:FluxRecover}
\citet{Zhang2025} assessed the impact of missing flux on molecular line emission in the M82 SMA observations presented here, using total power-corrected CO(2-1) emission. They report a missing flux of less than 5\% for individual sightlines at 4$''$. This is expected since the molecular line emission originates from more compact regions: due to the rotation of the central molecular region, emission is not uniform across the entire disk but rather confined to a fraction of the disk per channel. Consequently, the emission is generally more compact than the largest recoverable scale, even when considering a diffuse CO emission component. \medskip 

This assumption, however, does not hold for the continuum emission. Figure \ref{fig:mrs} demonstrates that even in the most optimistic scenario (i.e., when M82's continuum emission aligns with the direction of the shortest baselines), the M82 observations are at the threshold of flux filtering due to the maximum recoverable scale. To quantify the degree of interferometric filtering, we use CASA \texttt{simobserve} to simulate mock continuum observations for three different tracks. We use the total power-corrected NOEMA+30m $^{12}$CO(1-0) moment-0 map as input for the mock continuum observations. For consistency, we assume all three tracks observe at 230\,GHz with pwv=4mm\footnote{The actual observations were performed at different frequencies. However, to obtain a consistent estimate, we simulate all observations at the same frequency.}. The simulated track times match the actual on-source times, noting that \texttt{simobserve} assumes continuous and symmetric observations around the meridian crossing, which may lead to differences between the resulting uv tracks and the actual observed ones. For imaging, we apply CASA's \texttt{tclean} function and manually clean the data until the residual shows no emission. \medskip

\begin{figure*}
    \centering
    \includegraphics[width=\linewidth]{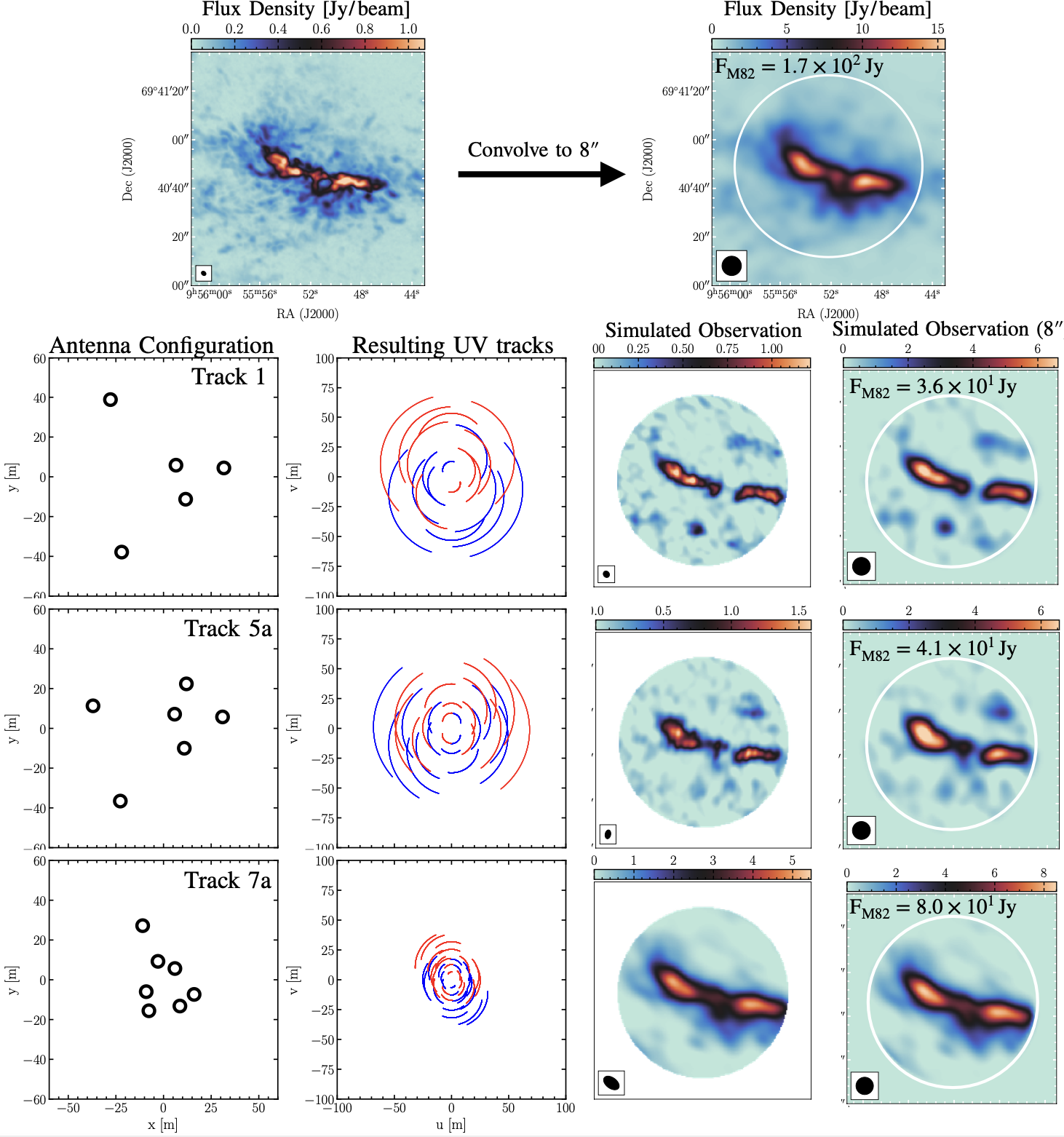}
    \caption{\textbf{Mock M82 continuum observations.} We use NOEMA+30m $^{12}$CO(1-0) moment-0 data as input to produce mock continuum observations for three different tracks that combined represent well the overall tracks of the M82 wide-band survey. The simulations are done using the CASA \texttt{simobserve} function. We simulate the observations at 230\,GHz and at a pwv of 4mm for a consistent comparison of the modeling. The simulations are then imaged using \texttt{tclean}. The top left panel shows the input observations. The following panels on the left show the antenna configuration per track and the resulting uv sampling (matching the on-source time to the actual observations per track. The next column shows the resulting image obtained when cleaning the observations. The right-most column shows the images convolved to a circular beam of 8$''$. For reference, each panel on the right also has the extracted flux from within the central aperture shown in white.}
    \label{fig:flux_sim}
\end{figure*}

Figure \ref{fig:flux_sim} presents the results of these continuum emission simulations. The top two panels show the input image used for the simulations. For consistent comparison, all resulting images are convolved to a circular 8$''$ beam, and the flux is extracted within the circular aperture indicated in the panels on the right. The right panels show the antenna configuration used for each track and the resulting uv tracks for the mock observations. The final image is obtained by cleaning the mock observations and then convolving them to the 8$''$ circular beam. We selected these three tracks because they represent a good cross-section of the setup and configurations we used across all tracks. \medskip

Regarding the extracted flux, a significant flux filtering effect is evident. The input observations have a flux of approximately $1.7 \times 10^2$\,Jy within the aperture. In contrast, the flux extracted from the mock observations constitutes only 25\%-50\% of the input flux. For track 7, the extracted flux is approximately $8 \times 10^1$\,Jy, while for track 1, it is only approximately $3.6 \times 10^1$\,Jy. These simulations demonstrate that for continuum emission observations, the SMA data are of limited use, as they fail to recover the extended flux component. However, we emphasize that for line emission, this effect is less critical, as shown by \citet{Zhang2025}.

\section{Spectral line atlas}

{\autoref{tab:line_atlas} provides the integrated brightness temperature measurements of detected millimeter lines in the 199--314 GHz frequency range for the three knots separately. {We note that the table does not include the lines in the {248.8-256.8\,GHz} range for which only coarser resolution observations are available.} The measurement  is taken on the spectrum of the data convolved to 4.2$''$ extracted from the 8.4$''$ aperture centered on the three knots (see Fig. \ref{fig:M82_illustration}). In case of a non-detection (above $2\sigma$), the $2\sigma$ upper limit is given.}
\begin{table*}
\caption{Molecular line measurements (integrated brightness temperature $W_{\rm line}$ and corresponding measured uncertainty $\sigma_{W}$)}
\label{tab:line_atlas}
\centering
\footnotesize
\begin{tabular}{llcc|cc|cc|c}
\hline\hline
& & \multicolumn{2}{c}{Knot A}& \multicolumn{2}{c}{Knot B}& \multicolumn{2}{c}{Knot C}&\\
Line & Frequency & $W_{\rm line}$ & $\sigma_{W_{\rm line}}$& $W_{\rm line}$ & $\sigma_{W_{\rm line}}$& $W_{\rm line}$ & $\sigma_{W_{\rm line}}$& remark\\ 
& [GHz] & [K km/s] & [K km/s] & [K km/s] & [K km/s] & [K km/s] & [K km/s]  \\\hline
CH$_3$C$_2$H(12--11) & 205.077 & 16.0 & 1.8 &20.0 & 1.5 &12.3 & 1.8 & m \\
H31$\alpha$ & 210.501 &3.0 & 0.3 &5.8 & 0.4 &2.4 & 0.3 &\\
o-H$_2$CO(3$_{1,3}$--2$_{1,2}$) &211.210& 9.7 & 0.4 &9.8 & 0.3 &7.1 & 0.4 &\\
c-C$_3$H$_2$(3$_{3,0}$--2$_{2,1}$) & 216.279 & 4.5 & 0.3 &4.2 & 0.2 &3.0 & 0.3 & b\\
c-C$_3$H$_2$(6$_{0,6}$--5$_{1,5}$) & 217.822 &5.5 & 0.3 &6.7 & 0.2 &3.8 & 0.4 & m \\
c-C$_3$H$_2$(5$_{1,4}$--4$_{2,3}$) & 217.940 &3.5 & 0.3 &3.8 & 0.2 &2.4 & 0.4 & m\\
p-H$_2$CO(3$_{0,3}$--2$_{0,2}$) & 218.222 & 4.2 & 0.4 &3.9 & 0.5 &3.2 & 0.5 &\\
p-H$_2$CO(3$_{2,2}$--2$_{2,1}$) & 218.476 &1.6 & 0.4 &2.3 & 0.2 &$<$0.7 & -- & \\
p-H$_2$CO(3$_{2,1}$--2$_{2,0}$) & 218.760 &1.4 & 0.4 &2.0 & 0.2 &2.1 & 0.4 &\\
C$^{18}$O(2--1) & 219.560 & 40.0 & 1.7 &31.8 & 1.6 &44.3 & 1.1  \\
SO(6$_5$--5$_4$) & 219.949 & 2.8 & 0.5 &1.7 & 0.3 &1.5 & 0.4 & \\
$^{13}$CO(2--1) & 220.399 & 130.1 & 0.9 &99.8 & 0.6 &134.5 & 0.9 &\\
CH$_3$C$_2$H(13--12) & 222.16 & 17.5 & 1.9 &17.3 & 1.6 &14.7 & 2.0 & m \\
C$^{17}$O(2--1) & 224.714 &5.7 & 1.4 &$<$2.5 & -- &6.3 & 1.6 &\\
o-H$_2$CO(3$_{1,2}$--2$_{1,1}$) & 225.697& 7.8 & 1.5 &5.5 & 1.2 &4.5 & 2.0 & \\
CN(3/2--3/2) & 226.333 & 10.8 & 1.6 &14.1 & 1.3 &7.8 & 2.1 & \\
CN(3/2--1/2) & 226.658 & 31.9 & 1.6 &39.6 & 1.3 &27.4 & 2.1 & \\
CN(5/2--3/2) & 226.876 & 48.2 & 1.6 &66.4 & 1.3 &37.8 & 2.0 & \\
$^{12}$CO(2--1) & 230.538 & 1245 & 3 &1133 & 7 &1391 & 13 &\\
H30$\alpha$ & 231.901 &3.4 & 0.4 &5.3 & 0.2 &2.3 & 0.3 &\\
CH$_3$C$_2$H(14--13) & 239.252 & 15.8 & 0.9 &16.8 & 0.8 &10.1 & 1.2 & m\\
C$^{34}$S(5--4) & 241.016 & 3.1 & 0.8 &$<$0.9 & -- &$<$1.2 & -- & \\
CS(5--4) & 244.936&11.5 & 0.8 &10.2 & 0.9 &8.6 & 1.0 & \\
%CH$_3$C$_2$H(15--14) & 256.337 & 10.0 & 0.7 &10.5 & 0.5 &7.9 & 0.9 & m, b \\
C$_2$H(3--2) & 262.006 & 47.8 & 1.0 &48.1 & 1.2 &24.6 & 1.4 & \\
HCN(3--2) & 265.886 & 17.1 & 2.3 &18.5 & 2.2 &11.2 & 3.5 & \\
HCO$^+$(3--2) & 267.558  & 45.9 & 2.1 &48.6 & 2.7 &28.9 & 4.5 &\\
HNC(3--2) & 271.981 &10.5 & 2.0 &15.8 & 1.3 &5.9 & 2.4 &\\
CH$_3$C$_2$H(16--15) & 273.420 & 12.1 & 2.1 &11.4 & 1.3 &5.4 & 2.6 & m\\
N$_2$H$^+$(3--2) & 279.512 & 2.4 & 1.0 &4.4 & 0.9 &6.4 & 1.3 &\\
o-H$_2$CO(4$_{1,4}$--3$_{1,3}$) & 281.526 & 4.8 & 0.7 &2.8 & 0.4 &$<$2.3 & -- & \\
H28$\alpha$ & 284.251 & $<$1.2 & -- &2.2 & 0.5 &$<$1.8 & -- & \\
CH$_3$C$_2$H(17--16) & 290.502 & 2.8 & 1.0 &10.6 & 1.0 &$<$2.7 & -- & m \\
CS(6--5) & 293.912 & 7.7 & 0.6 &6.5 & 0.5 &4.7 & 1.4 & \\
o-H$_2$CO(4$_{1,3}$--3$_{1,2}$) & 300.837 &1.4 & 0.4 &2.6 & 0.2 &$<$1.2 & -- &\\
CH$_3$OH(3$_1$--3$_0$) & 305.474 &2.1 & 0.8 &2.3 & 0.6 &$<$2.2 & -- &\\
CH$_3$C$_2$H(18--17) & 307.583 &3.9 & 1.0 &5.2 & 0.8 &2.7 & 1.2 & m\\ \hline
\end{tabular}
\tablefoot{
\tablefoottext{m}{multiplet (blended) line}
\tablefoottext{b}{multi-species blended line. This table is available as a machine-readable table, too.\\ The lines are ordered by their respective rest-frame frequency, across the three knots. If the line is not detected with a signal-to-noise of 2$\sigma$, we provide the 2$\sigma$ upper limit. {This table does not include measurements for the lines within the {248.8--256.8\,GHz} window for which only coarse 8$''$ angular resolution are available.} }
}
\end{table*}

\begin{figure*}
    \centering
    \includegraphics[width=.9\textwidth]{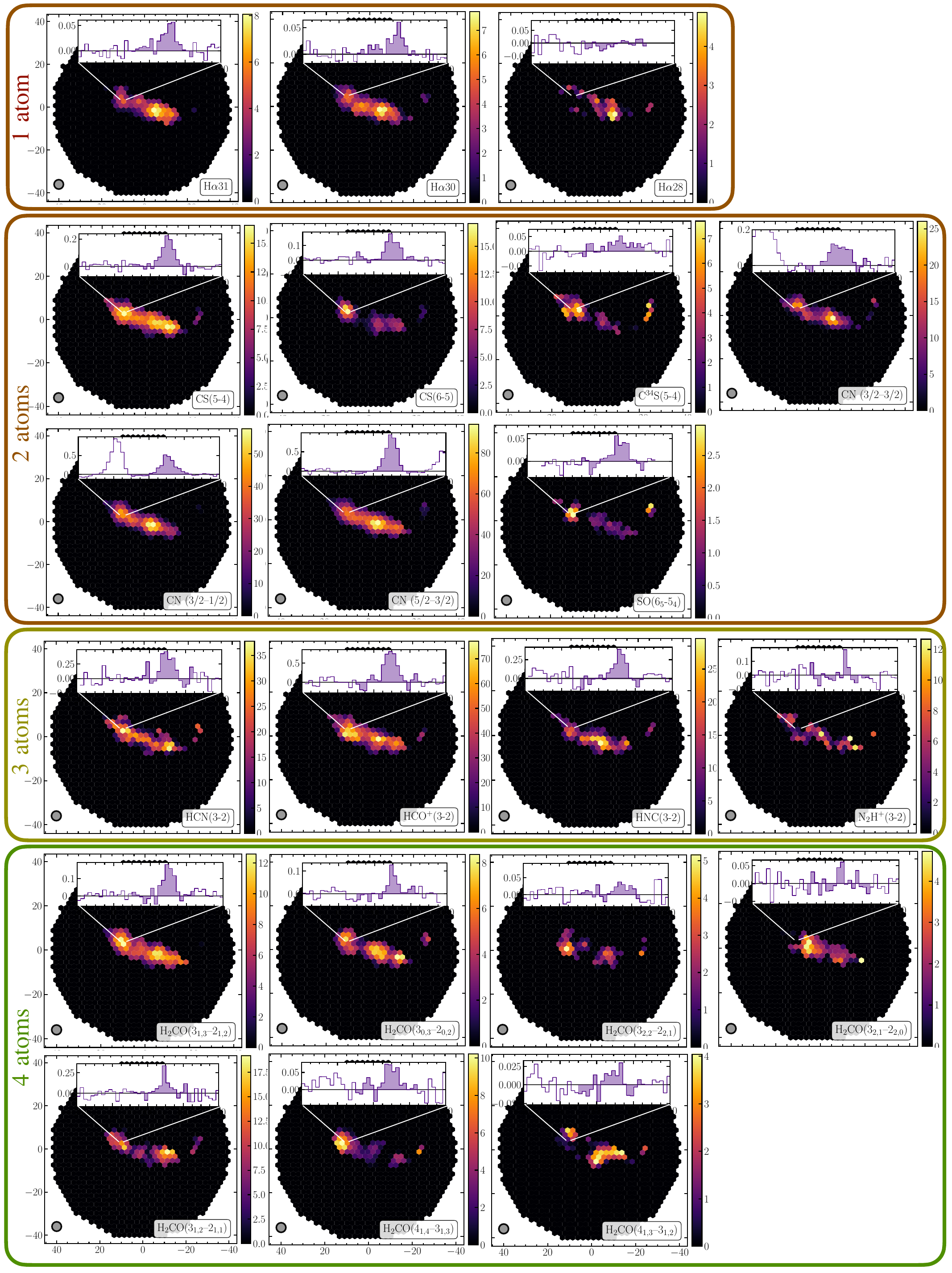}
    \caption{\textbf{Moment-0 maps of additional molecular lines in the 199--314 GHz regime.}  These panels present the moment-0 map for some of the additional lines detected within SMA wide-band observations. The inset panel shows the extracted spectrum from the green aperture highlighted in each map. The dashed line within the inset panel shows the rest-frequency of the extracted line (shift due to redshift of M82). }
    \label{fig:line_overview}
\end{figure*}

\begin{figure*}
    \centering
    \includegraphics[width=.675\textwidth]{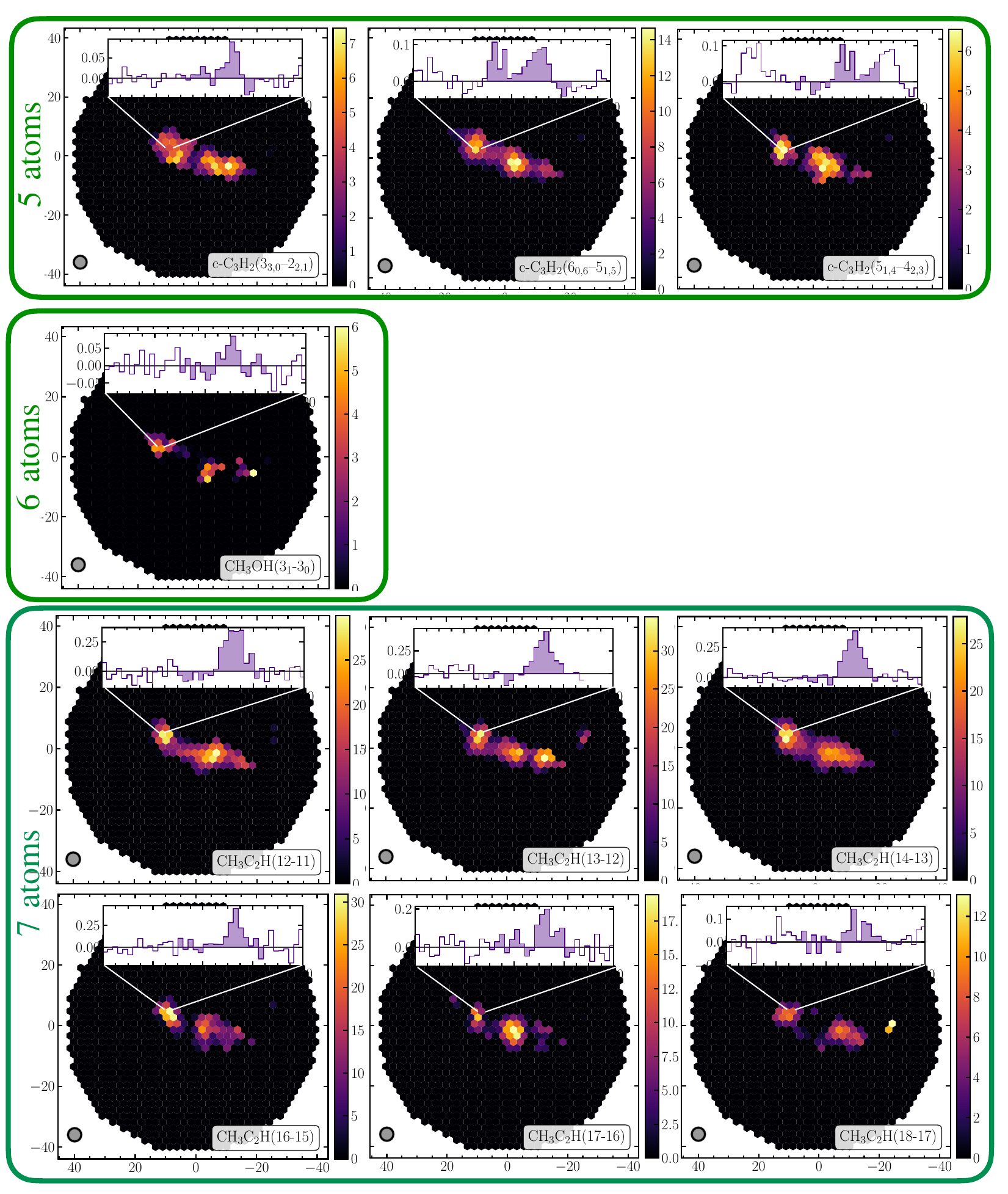}
    \caption{\textbf{Moment-0 maps of additional molecular lines in the 199--314 GHz regime (continued).} }
    \label{fig:line_overview2}
\end{figure*}

For additional reference, Figs. \ref{fig:line_overview} and \ref{fig:line_overview2} illustrate the moment-0 maps of the different spectral lines we detect in the 199--314 GHz frequency regime. The panels are sorted by atoms per species.

\section{Rotational level diagram}
\label{app:rotdiag}
Our rotational level analysis follows the description by \citet{Martin2006_ngc253} and \citet{Davis2013},  {with \citet{Goldsmith1999} providing a more detailed presentation of the method.} The upper-level column density under local thermal equilibrium is characterized as follows:
\begin{equation}
    \frac{N_u}{g_u} = \eta(T_{\rm ex}, T_{\rm bg}, \tau)\left(\frac{8\pi k_{\rm B}\nu^2}{hc^3A_ug_u}\right)\left(\eta_{\rm beam}\frac{W_{\rm line}}{\rm K\,km\,s^{-1}}\right)
\end{equation}
In this equation, $\eta(T_{\rm ex}, T_{\rm bg}, \tau)$ is a correction term that accounts for optical depth effects for a given excitation temperature, $T_{\rm ex}$ and background temperature $T_{\rm bg}$:
\begin{equation}
    \eta(T_{\rm ex}, T_{\rm bg}, \tau) \equiv \frac{\tau}{1-e^{-\tau}}\left(1-\frac{e^{h\nu/k_{\rm B}T_{\rm ex}} -1}{e^{h\nu/k_{\rm B}T_{\rm bg}} -1}\right)^{-1}
\end{equation}
{In addition, $\eta_{\rm beam}$ corrects the integrated brightness temperature for beam dilution effects.}
{Following the approach by \citet{Martin2006}}, we set $\eta(T_{\rm ex}, T_{\rm bg}, \tau)=1$, which only holds under the assumptions that (i) the line is optically thin and (ii) the $T_{\rm ex}{\gg}T_{\rm bg}$. In particular the first assumptions might not hold everywhere, leading to a potential underestimation of the abundances. {Therefore, our derived column densities should be interpreted as lower limits.  We also set  $\eta_{\rm beam}=1$, since \citet{Krieger2021} find a similar molecular gas morphology at 30\,pc  as we find at 70\,pc resolution with the three main knots. However, again, we note that in case of beam dilution effects, we would underestimate the column density. Therefore, the rotation analysis focuses rather on the relative trends across the three knots, A, B, and C for each species individual, while the absolute values of the column density measurement should be interpreted carefully as lower limits.} 

The rotational diagram consists of plotting $\log_{10}(N_u/g_u)$ against $E_u/k_{\rm B}$. By fitting a linear regression line through the measurements, we can derive an estimate for the total column density, $N$ and rotational temperature, $T_{\rm rot}$ as follows:
\begin{equation}
    \underbrace{\log_{10}\left(N_u/g_u\right)}_{y} = -\frac{\log_{10}(e)}{T_{\rm rot}}\underbrace{\frac{E_u}{k_{\rm B}}}_{x} + \log_{10}\left(\frac{N}{Z}\right)
\end{equation}
The slope of the regression line thus relates to the rotational temperature and the intercept to the total column density. $Z$ corresponds to the partition function of the particular species investigated.

\paragraph{Blended lines} Certain molecular features consist of a superposition of unresolved, so called blended, transitions. To construct the rotational diagram, we have to decompose the intensity of a single transition from the blended line emission. We follow the approach outlined by \citet{Martin2006_ngc253}. For a given $J$ transition, the ratio of two $K$ transition flux, W$'$ and W$''$ is given by
\begin{equation}
    \frac{W'}{W''} = \frac{\nu''^2A'_{ul}g'_{ul}}{\nu'^{2}A''_{ul}g''_{ul}} e^{(E''_u - E'_u)/k_{\rm B}T^0_{\rm rot}}
\end{equation}

For CH$_3$C$_2$H, we calculate the relative contribution up to $K=4$ for a given blended $J$ line. We assume $T_{\rm kin}{=}T_{\rm rot}$, so that the labels are described by a single rotation temperature. Overall, we note that our assumptions result in a potential overestimation by a factor of 2-3 for the methylacetylene column density.

\begin{table*}
    \caption{Column densities of the observed molecules with optically thin emission in knot A, B, and C. }
    \label{tab:columndensity_estime}
    \centering
    \begin{tabular}{c c c c c c}\hline \hline
        Molecule & Reference (Line)  && $N_{\rm mol}$ && $\tau^*$  \\ 
        & & & [$\log_{10}\rm(N/ cm^{-2})$]&\\
        &&A&B&C&\\\hline
         C$^{18}$O & C$^{18}$O(2-1) &$16.4{\pm0.1}$ &$16.3{\pm0.1}$&$16.4{\pm0.1}$& 0.252\\
         C$^{17}$O & C$^{17}$O(2-1) & $15.5 {\pm}0.1$& ${<}15.5$&$15.6 {\pm}0.1$&0.028\\
         CH$_3$C$_2$H &\autoref{tab:abundance_results} & 15.3${\pm}$0.1 &15.3${\pm}$0.1 &15.1${\pm}$0.1&0.003 \\
         H$_2$CO & \autoref{tab:abundance_results}$^{\star\star}$ & $14.4{\pm}0.5$&$13.9{\pm}0.5$ &$14.4{\pm}0.5$&0.038\\
         CS & \autoref{tab:abundance_results} & $13.6{\pm}0.3$&$13.8{\pm}0.4$&$13.9{\pm}0.4$&0.156 \\
         SO & SO(6$_5$--5$_4$) &$13.6{\pm}0.3$ &$13.4{\pm}0.3$ &$13.2{\pm}0.3$ &0.007\\
         CH$_3$OH & CH$_3$OH(3$_1$--3$_0$) & $13.8{\pm}0.2$ &$13.8{\pm}0.2$ &${<}13.8$ &0.018 \\
         c-C$_3$H$_2$& c-C$_3$H$_2$(3$_{3,0}$--2$_{2,1}$) &$13.7{\pm}0.1$  &$13.6{\pm}0.2$&$13.5{\pm}0.2$&0.017\\
         HCN & HCN(3-2) & $13.3{\pm}0.2$ &$13.3{\pm}0.2$ &$13.1{\pm}0.2$ &0.547\\
         HNC & HNC(3-2) & $13.0{\pm}0.2$&$13.2{\pm}0.2$&$12.8{\pm}0.2$&0.437\\
         HCO$^{+}$ & HCO$^{+}(3-2)$&$13.4{\pm}0.2$&$13.5{\pm}0.2$&$13.2{\pm}0.2$&0.499\\
         N$_2$H$^{+}$&N$_2$H$^{+}$(3-2)&$11.9{\pm}0.2$&$12.2{\pm}0.1$&$12.3{\pm}0.1$&0.099\\
         C$^{34}$S&C$^{34}$S(5-4)&$13.1{\pm}0.4$&${<}12.7$&${<}12.7$&0.015\\\hline
    \end{tabular}
    \tablefoot{For the molecules for which a rotational level analysis is not available, the column density is derived assuming $T_{\rm rot}=20{\pm10}\,\rm K$. The column densities are then derived using the integrated intensity of the reference line (if not adopted from the rotational level analysis in this study presented in \autoref{tab:abundance_results})  indicated in the second column. \\ $^{*}$ The opacity is adopted from \citet{Martin2021} and derived for NGC253. We do not expect the difference to impact the corrected column density by more than 0.3\,dex.\\ $^{**}$ Total H$_2$CO column density calculated assuming a 1:3 para-to-ortho ratio.}

\end{table*}

{In addition, \autoref{tab:columndensity_estime} provides an estimate of the column densities of the detected species in knot A, B, and C under the assumption of a rotation temperature of $T_{\rm rot}=20{\pm}10\,$K. We note that this assumption biases the derived column density for temperatures significantly above or below 20 K (which is the case if $T_{\rm rot} {>} 100 \,\rm K$ or $T_{\rm rot} {<} 5 \,\rm K$). The integrated intensity for the column density estimation is adopted from \autoref{tab:line_atlas}. The Table also provides the assumed opacity for the column density correction adopted from \citet{Martin2021}. We note that these opacities are derived from NGC253. In general, we expect the underlying opacity of M82 to be of similar order, so the derived column density correction should be within 0.3\,dex.}

\end{appendix}

\end{document}